\documentclass[a4paper,11pt]{article}
\pdfoutput=1 % if your are submitting a pdflatex (i.e. if you have
\usepackage{jheppub} % for details on the use of the package, please
\usepackage[T1]{fontenc} % if needed

\usepackage{tikz,placeins}
\usetikzlibrary{arrows.meta,decorations.markings}
\usepackage[T1]{fontenc}

\newcommand{\tr}{\mbox{Tr}}

\title{Integrability of flavored ABJM theory from algebraic Bethe ansatz}

 \author[a,1]{Nan~Bai,\note{Corresponding authors.}}
 \author[a]{Ming-Qiang~Hou,}
 \author[a]{Mao-Zhong~Shao,}
 \author[b,c,1]{Jun-Bao~Wu}

\affiliation[a]{Department of Physics, Guangxi Normal University, Guilin 541004, P. R. China}
\affiliation[b]{Center for Joint Quantum Studies and Department of Physics, School of Science, Tianjin University, 135 Yaguan Road, Tianjin 300350, P. R. China }
\affiliation[c]{Peng Huanwu Center for Fundamental Theory, 96 Jinzhai Road, Hefei, Anhui 230026, P. R. China}

\emailAdd{bainan@mailbox.gxnu.edu.cn}
\emailAdd{houmq@stu.gxnu.edu.cn}
\emailAdd{mzshao@stu.gxnu.edu.cn}
\emailAdd{junbao.wu@tju.edu.cn}
\abstract{We establish the integrability of the flavored ABJM open spin chain by constructing operator-valued soliton non-preserving reflection matrices. The resulting double row transfer matrix generates the Hamiltonian obtained from field theory. Assuming a dressing relation motivated by fusion, we combine the nested algebraic and analytic Bethe ansatze to obtain coupled Bethe equations for the two excitations. We also find a connection between the right boundary reflection matrix and a chiral one-site integrable boundary state.}

\begin{document}
\maketitle
\flushbottom
\section{Introduction}

Integrability provides a nonperturbative approach to investigating the dynamics of the canonical $AdS_4/CFT_3$ correspondence. In the planar Aharony-Bergman-Jafferis-Maldacena (ABJM) theory~\cite{Aharony:2008ug}, an $\mathcal N=6$ superconformal Chern--Simons matter theory in three dimensions, integrability is  manifest in the spectral problem at weak coupling:  At two-loop order, the planar anomalous dimension matrix of scalar single trace operators maps to the Hamiltonian of an integrable closed $SU(4)$ spin chain with alternating fundamental and antifundamental sites~\cite{Minahan:2008hf,Bak:2008cp}. On the gravity side, the supercoset sigma model on $AdS_4\times\mathbb{CP}^3$ admits a Lax connection whose flatness condition encodes the classical integrability~\cite{Arutyunov:2008if,Stefanski:2008ik,Sorokin:2010wn}. At finite coupling, factorized magnon scattering leads to an asymptotic Bethe ansatz that describes the spectrum of long operators to all loop orders~\cite{Gromov:2008qe,Ahn:2008aa}, while the quantum spectral curve incorporates wrapping corrections at finite length~\cite{Cavaglia:2014exa}. This essentially solved the planar spectral problem.

The  closed chain description also extends to deformations and orbifolds of ABJM theory. For the $\beta$- and $\gamma$-deformations, integrable alternating spin chains govern the planar mixing of scalar single trace operators at two loops~\cite{He:2013hxd}. For the $\gamma$-deformation, twisted asymptotic Bethe equations were subsequently proposed to describe the spectrum beyond two loops~\cite{Chen:2016geo}. A certain double-scaling limit of $\gamma$-deformed ABJM theories
leads to three-dimensional integrable fishnet theories with
the gauge fields decoupled~\cite{Gurdogan:2015csr,Caetano:2016ydc}. The resulting theories are simpler while still preserving integrability. In $\mathbb{Z}_n$ orbifold ABJM theories, inserting an orbifold group element in the trace imposes twisted boundary conditions on the alternating chain, leading to the corresponding Bethe equations for the scalar sector at two loops~\cite{Bai:2016pxs}. Asymptotic all-loop Bethe ansatz equations were also proposed in this paper.

Besides the closed chains associated with single trace operators, studies of integrability have considered open spin chains arising from scalar mesonic operators in $\mathcal N=3$ flavored ABJM theory~\cite{Bai:2017jpe,Wu:2017tkc} and from determinant operators with open string insertions in ABJM theory~\cite{Chen:2018sbp,Bai:2019soy}. In the flavored theory, the planar anomalous dimension matrix of scalar mesonic operators at two loops takes the form of an alternating open spin chain Hamiltonian. The fundamental matters at the two ends correspond to the boundary spins. The magnon reflection matrices obtained by coordinate Bethe ansatz (CBA) satisfy the boundary Yang--Baxter equation (BYBE) with the bulk scattering matrix, providing evidence for integrability~\cite{Bai:2017jpe}. Allowing the coefficients of the boundary terms to vary, the analysis in ref.~\cite{Wu:2017tkc} identified the flavored ABJM interaction as the only nontrivial choice compatible with the BYBE. For determinant-like operators dual to open strings ending on a maximal giant graviton, the coordinate Bethe ansatz provided evidence for integrability~\cite{Chen:2018sbp}, which was later proved within the algebraic Bethe ansatz (ABA) by constructing commuting double row transfer matrices from suitable projected $K$-matrices~\cite{Bai:2019soy}. It is therefore natural to ask whether one can construct $K$-matrices that encode the interaction of each boundary spin with the two adjacent bulk sites and use them to establish the integrability of the flavored open spin chain within the framework of algebraic Bethe ansatz. This is one of the central questions to be addressed in this work.

The flavored ABJM theory considered here has gauge group $U(N_c)_k\times U(N_c)_{-k}$ and one massless fundamental hypermultiplet~\footnote{The studies here also apply to the case with $N_f$ flavors when $N_f\ll N_c$.}. In the probe limit, these hypermultiplets are dual to D6-branes that fill $AdS_4$ and wrap $\mathbb{RP}^3\subset\mathbb{CP}^3$~\cite{Hohenegger:2009as, Gaiotto:2009tk, Hikida:2009tp}. The dependence of the probe D6-brane embedding on the flavor mass has been used to study both Hall transport and meson spectra. In the presence of fractional D2-branes, varying the flavor mass models a transition between fractional quantum Hall plateaus~\cite{Hikida:2009tp}, while for massive flavors, fluctuations of the D6-brane embedding determine the masses of scalar meson modes~\cite{Zafrir:2012yg}. The brane construction also gives a geometric interpretation of the vacuum structure of the flavored theory. In the M-theory lift, the motion of M2-branes in the dual geometry reproduces one branch of the quantum moduli space~\cite{Gaiotto:2009tk}. In backgrounds with dynamical massless flavors, a probe D6-brane carrying quantized internal flux also provides a holographic description of gapped quantum Hall states~\cite{Bea:2014yda}. On the field theory side, we take the planar limit with a fixed number of flavors. The bulk interactions at two loops then coincide with those of the ABJM spin chain. The addition of fundamental hypermultiplets reduces the $R$-symmetry from $SU(4)_R$ to $SU(2)_R$. The scalar fields at each end of a mesonic operator form a doublet under this residual symmetry, giving rise to a boundary spin that couples to the two adjacent bulk sites. Constructing a transfer matrix that generates such boundary interactions has proved difficult. Reference~\cite{Bai:2024qdg} attempted this construction using a fused model and found that $K$-matrices satisfying the standard untwisted BYBE cannot yield the required boundary terms.

We resolve this problem by constructing soliton non-preserving (SNP) reflection matrices for the flavored ABJM chain. In affine Toda field theory, such a reflection converts an incoming soliton into an antisoliton at the boundary~\cite{Gandenberger:1998eb}. The corresponding reflection matrices satisfy the twisted BYBE~\cite{Doikou:2000yw,Arnaudon:2004sd,Avan:2014noa}. Recall that the closed spin chain of the original ABJM theory has two monodromy matrices, one with a fundamental auxiliary space and the other with an antifundamental auxiliary space. We use the SNP reflection matrices to combine them into a single double row transfer matrix for the flavored open chain. To incorporate the boundary spins, we require the SNP reflection matrices to be operator-valued, with entries acting on the $SU(2)_R$ doublet at each end of the chain. The resulting transfer matrix generates the full Hamiltonian derived from field theory, including the coupling of each boundary spin to its two neighboring bulk sites. This establishes the integrability of the open spin chain describing the mixing of scalar mesonic operators in planar flavored ABJM theory at two-loop order.

The second question we address in this work concerns the spectrum of the integrable open spin chain. It is easy to show that the spin chain has the full $SU(2)_R\times SU(2)_D$ symmetry, and we therefore consider a two-level nested algebraic Bethe ansatz (NABA). At the first level, we show that the spectral problem with only $D$-excitations reduces to that of a periodic spin-$1/2$ Heisenberg XXX chain. Starting from the eigenvalues obtained in this sector, we incorporate the $R$-excitations by introducing additional dressing factors within the analytic Bethe ansatz. Using antisymmetric fusion and assuming a factorized form of the quantum determinant on excited states, we obtain a dressing relation that fixes the undetermined shift in the ansatz. The two coupled sets of Bethe equations then follow from the analyticity of the resulting transfer-matrix eigenvalues. The energies predicted by these equations are in good agreement with those obtained by exact diagonalization for short chains.

We also find that the right boundary $K$-matrix of the flavored chain can be obtained from the local $KT$-relations used in ref.~\cite{Bai:2026hun} to construct integrable boundary states of the closed ABJM spin chain. The connection between integrable initial states and boundary integrability was established in the study of quantum quenches~\cite{Piroli:2017sei} and subsequently developed into a construction of integrable matrix product states from solutions of the reflection equation~\cite{Pozsgay:2018dzs}. In ABJM theory, overlaps of such states with Bethe eigenstates have been used to compute correlation functions. Examples include three-point functions involving giant graviton operators~\cite{Yang:2021hrl} and one-point functions of local operators in the presence of half-BPS domain walls~\cite{Kristjansen:2021abc,Gombor:2022aqj}, certain supersymmetric Wilson loops~\cite{Jiang:2023cdm}, or supersymmetric monodromy defects~\cite{Kristjansen:2026qlx}. In the chiral one-site case, projecting the Clifford solution of the local $KT$-relations onto its $SU(2)_R$ doublet reproduces our SNP reflection matrix up to a shift of the spectral parameter and an overall normalization. This is analogous to the relation between a one-site integrable matrix product state and the operator-valued reflection matrix of the defect spin chain in $\mathcal N=4$ super Yang--Mills theory~\cite{Pozsgay:2018dzs,DeWolfe:2004zt}.

The paper is organized as follows. Section~\ref{sec2} reviews the alternating closed spin chain of ABJM theory and the open chain associated with scalar mesonic operators in $\mathcal N=3$ flavored ABJM theory. In section~\ref{sec3}, we construct the SNP reflection matrices and show that the corresponding double row transfer matrix reproduces the two-loop Hamiltonian obtained from field theory. In section~\ref{sec4}, we combine the nested algebraic Bethe ansatz with the analytic Bethe ansatz to obtain the coupled Bethe ansatz equations for the $D$- and $R$-excitations. Section~\ref{sec5} shows how the right boundary $K$-matrix follows from the local $KT$-relations for chiral one-site integrable states. We conclude in section~\ref{sec6}. Appendix~\ref{app:abjm-short-chains} compares the energies
predicted by the Bethe equations with those obtained by exact
diagonalization for short chains and examines the spectral
completeness of the analytic Bethe ansatz for $N=2$ and $N=4$.

\section{Flavored ABJM model}
\label{sec2}
In this section, we will first review the original ABJM theory and the integrable closed spin chain associated with local single trace composite operators. We will then turn to flavored ABJM theory and the open spin chain arising from mesonic operators. In the course of this review, we will introduce our notational conventions and formulate the main questions addressed in this paper.

\subsection{The integrable closed spin chain of ABJM theory}
\label{sec:abjm-closed}
ABJM theory is a three-dimensional $\mathcal N=6$ superconformal Chern--Simons matter theory describing $N_c$ coincident M2-branes at the tip of $\mathbb C^4/\mathbb
Z_k$~\cite{Aharony:2008ug}. Its gauge group is the direct product $U(N_c)_k\times U(N_c)_{-k}$, with Chern--Simons levels $k$ and $-k$, respectively. The
four complex scalars $X^I$ and their fermionic partners $\psi_I$, with $I=1,\ldots,4$, transform in the bifundamental representation $(\mathbf
N_c,\overline{\mathbf N}_c)$. Each field thus carries two implicit gauge indices, one fundamental under the first factor and one antifundamental under the
second.

The $\mathcal N=6$ supersymmetry fixes the R-symmetry algebra to be $\mathfrak{so}(6)\simeq\mathfrak{su}(4)$. Under $SU(4)_R\simeq\mathrm{Spin}(6)$, the
scalars $X^I$ transform in the fundamental representation and the fermions $\psi_I$ in the antifundamental~\cite{Benna:2008zy}. Table~\ref{tab:abjm-matter}
summarizes the gauge and R-symmetry representations. In matrix notation, a gauge transformation $(g,\hat g)$ and an R-symmetry rotation $U$ act on the
scalars as
\begin{equation}
  X^I \longmapsto U^I{}_J\,g X^J\hat g^{-1},
  \qquad
  X^\dagger_I \longmapsto (U^{-1})^J{}_I\,\hat g X^\dagger_J g^{-1}.
  \label{sec2.1:eq1}
\end{equation}

\begin{table}[htbp]
  \centering
  \begin{tabular*}{0.62\linewidth}{@{\extracolsep{\fill}}lccc@{}}
    \hline
    Field & $U(N_c)_k$ & $U(N_c)_{-k}$ & $SU(4)_R$ \\
    \hline
    $X^I$             & $\mathbf N_c$            & $\overline{\mathbf N}_c$ & $\mathbf 4$ \\
    $X^\dagger_I$     & $\overline{\mathbf N}_c$ & $\mathbf N_c$            & $\overline{\mathbf 4}$ \\
    $\psi_I$          & $\mathbf N_c$            & $\overline{\mathbf N}_c$ & $\overline{\mathbf 4}$ \\
    $\psi^{\dagger I}$& $\overline{\mathbf N}_c$ & $\mathbf N_c$            & $\mathbf 4$ \\
    \hline
  \end{tabular*}
  \caption{Gauge and R-symmetry representations of the ABJM matter fields.}
  \label{tab:abjm-matter}
\end{table}

In the scalar sector, the bifundamental transformation law allows us to contract the gauge indices by alternating $X$ and $X^\dagger$ and tracing over the
first gauge factor. This gives the gauge invariant local single trace operators
\begin{equation}
  \mathcal O^{I_1\ldots I_L}_{J_1\ldots J_L}
  =\operatorname{Tr}_{c}\!\left(
    X^{I_1}X^\dagger_{J_1}\cdots X^{I_L}X^\dagger_{J_L}\right).
  \label{sec2.1:eq2}
\end{equation}
The uncontracted $SU(4)_R$ indices label the local states of an alternating closed spin chain of length $2L$. The fields $X$ at odd sites transform in the fundamental representation $V\simeq\mathbf 4$, and
the conjugate fields $X^\dagger$ at even sites transform in the antifundamental representation $V^*\simeq\overline{\mathbf 4}$.\footnote{We use the
antifundamental representation to mean the dual of the fundamental. For a unitary representation, the dual is equivalent to the complex conjugate
representation.}

In the planar limit, $N_c,k\to\infty$ with $\lambda=N_c/k$ fixed, the first nontrivial mixing of these operators occurs at two loops. The
anomalous dimension matrix at this order is a sum of interactions, each acting on at most three consecutive sites. Minahan and
Zarembo~\cite{Minahan:2008hf} and Bak and Rey~\cite{Bak:2008cp} identified this matrix with the Hamiltonian of an integrable alternating $SU(4)$ spin
chain.

To describe the algebraic Bethe ansatz construction, let $e_a$, $a=1,\ldots,4$, be a basis of $V$ and let $e^a$ be the dual basis of $V^*$, with
$e^a(e_b)=\delta^a_b$. The matrix units on the two spaces are $e_a{}^b=e_a\otimes e^b\in \operatorname{End}(V)$ and $e^a{}_b=e^a\otimes e_b\in \operatorname{End}(V^*)$. In terms of these matrix units, the four invariant operators we need are
\begin{equation}
  \begin{aligned}
    \mathsf P &= e_a{}^b\otimes e_b{}^a
      \in\operatorname{End}(V\otimes V),\quad
    \mathsf P^* = e^a{}_b\otimes e^b{}_a
      \in\operatorname{End}(V^*\otimes V^*),\\
    \mathsf K &= e_a{}^b\otimes e^a{}_b
      \in\operatorname{End}(V\otimes V^*),\quad
    \mathsf K^* = e^a{}_b\otimes e_a{}^b
      \in\operatorname{End}(V^*\otimes V),
  \end{aligned}
  \label{sec2.1:eq3}
\end{equation}
where summation over repeated indices is understood. Here $\mathsf P$ and $\mathsf P^*$ are permutation operators on their respective tensor product spaces, while $\mathsf K$ and $\mathsf K^*$ are trace operators proportional to the rank one projectors onto the corresponding one-dimensional subspaces. For example, $\mathsf K(e_a\otimes e^b)=\delta_a^b\sum_c e_c\otimes e^c$, so $\mathsf K^2=4\mathsf K$. Following the convention of ref.~\cite{Bak:2008cp}, the four
$R$-matrices take the form
\begin{equation}
  \begin{aligned}
    R^{VV}(u)     &= u\,\mathsf I+\mathsf P, &
    R^{V^*V^*}(u) &= u\,\mathsf I+\mathsf P^*,\\
    R^{VV^*}(u)   &= -(u+2)\,\mathsf I+\mathsf K, &
    R^{V^*V}(u)   &= -(u+2)\,\mathsf I+\mathsf K^* .
  \end{aligned}
  \label{sec2.1:eq4}
\end{equation}
For any choice of $A,B,C\in\{V,V^*\}$ these matrices satisfy the Yang--Baxter equation
\begin{equation}
  R^{AB}_{12}(u-v)R^{AC}_{13}(u)R^{BC}_{23}(v)
  =R^{BC}_{23}(v)R^{AC}_{13}(u)R^{AB}_{12}(u-v).
  \label{sec2.1:eq5}
\end{equation}
Tracing the monodromy matrices over $V$ and $V^*$ gives the two transfer matrices of the periodic chain,
\begin{align}
&T_a(u)=R_{a1}^{VV}(u)R_{a2}^{VV^*}(u)\cdots R_{a,2L-1}^{VV}(u)R_{a,2L}^{VV^*}(u),\quad t_V(u)=\tr_a T_a(u),\label{sec2.1:eq6}\\
&T_{a^*}(u)=R_{a^*1}^{V^*V}(u)R_{a^*2}^{V^*V^*}(u)\cdots R_{a^*,2L-1}^{V^*V}(u)R_{a^*,2L}^{V^*V^*}(u),\quad t_{V^*}(u)=\tr_{a^*} T_{a^*}(u).\label{sec2.1:eq7}
\end{align}
The Yang--Baxter equation~\eqref{sec2.1:eq5} implies $[t_A(u),t_B(v)]=0$ for $A,B\in\{V,V^*\}$. Let $t(u)=t_V(u)t_{V^*}(u)$. Up to an additive constant, the two-loop Hamiltonian follows from the logarithmic derivative of $t(u)$ at $u=0$,
\begin{align}
  H_{\rm ABJM}
    &=\lambda^2\bigl[3L\,\mathsf I-t(0)^{-1}t'(0)\bigr]
      \nonumber\\
    &=\lambda^2\sum_{\ell=1}^{2L}
      \left[\mathsf I-\mathsf P_{\ell,\ell+2}
        +\tfrac12\bigl(\mathsf P_{\ell,\ell+2}\mathsf K_{\ell,\ell+1}
                     +\mathsf K_{\ell,\ell+1}\mathsf P_{\ell,\ell+2}\bigr)
      \right].
  \label{sec2.1:eq8}
\end{align}
This identifies the planar two-loop ABJM Hamiltonian as a conserved charge of the closed chain, thereby establishing the integrability of the original ABJM model. Note also that for even $\ell$, the permutation and trace operators in eq.~\eqref{sec2.1:eq8} are understood to be $\mathsf P^*_{\ell,\ell+2}$ and $\mathsf K^*_{\ell,\ell+1}$, respectively.

\subsection{The open spin chain of flavored ABJM theory}
\label{sec:abjm-open}

We now review the flavored ABJM model, which is obtained by coupling the original ABJM theory to fundamental hypermultiplets, each charged under a single gauge factor. In $\mathcal N=2$ language, a fundamental hypermultiplet consists of two chiral multiplets in the fundamental and antifundamental representations of that factor. The flavor couplings preserve $\mathcal N=3$ supersymmetry and reduce the $SU(4)_R$ symmetry acting on the bifundamental scalars to
$SO(4)$~\cite{Hohenegger:2009as,Gaiotto:2009tk,Bai:2017jpe,Hikida:2009tp}.

The action of the surviving symmetry is most transparent in terms of the double cover $\mathrm{Spin}(4)\simeq SU(2)_R\times SU(2)_D$. The first factor is
the $\mathcal N=3$ R-symmetry, and the second rotates the two bifundamental hypermultiplets. Accordingly, we write the four complex bifundamental scalars
$X^I$ as $X^{iA}$, with $i$ an $SU(2)_R$ index and $A$ an $SU(2)_D$ index. For each $A=1,2$, the chiral scalar $Z^A$ and the conjugate scalar $W^{\dagger
A}$ form the $SU(2)_R$ doublet $(X^{1A},X^{2A})$. In this notation the odd and even sites carry the following representations.\footnote{Although an $SU(2)$
doublet and its dual are equivalent as representations, they are carried by distinct site spaces. We keep the star in our notation to distinguish between these spaces.}
\begin{equation}
 V=\mathbf 2_R\otimes\mathbf 2_D,\qquad
 V^*=\mathbf 2_R^*\otimes\mathbf 2_D^* .
 \label{sec2.2:eq1}
\end{equation}
The scalars of each fundamental hypermultiplet form an $SU(2)_R$ doublet and are singlets of $SU(2)_D$. Let $Y^j$ be such a doublet in the fundamental
representation of the first gauge factor. Contracting the alternating product of bifundamental scalars with $Y^\dagger_i$ on the left and $Y^j$ on the
right gives the mesonic operator
\begin{equation}
 \widehat{\mathcal O}
 =Y^\dagger_i\,X^{i_1 A_1}X^\dagger_{i_2 A_2}\cdots
   X^{i_{N-1} A_{N-1}}X^\dagger_{i_N A_N}\,Y^j,\qquad N=2L .
 \label{sec2.2:eq2}
\end{equation}
Here $N$ counts the bifundamental sites. The remaining gauge indices are contracted with the fields at the two ends, so $\widehat{\mathcal O}$ is gauge invariant without a trace. The corresponding open chain has $N$ bulk sites and two boundary sites, with Hilbert space
\begin{align}
 \mathcal H_{\mathrm{open}}=
 \mathbf 2_R^*\otimes (V\otimes V^*)^{\otimes L}\otimes\mathbf 2_R .\label{sec2.2:eq3}
\end{align}
We label the two boundary sites $B_L^*$ and $B_R$ and denote the even bulk sites by $2^*,4^*,\ldots,N^*$. The star on the even sites reflects the reduction of the antifundamental representation $\mathbf{4}^*$ of $SU(4)_R$ to $\mathbf{2}_R^*\otimes\mathbf{2}_D^*$ under $SU(2)_R\times SU(2)_D$. The planar two-loop mixing matrix for these mesonic operators was computed in ref.~\cite{Bai:2017jpe}, with the number of fundamental hypermultiplets held fixed in the 't~Hooft limit. Interactions among the bulk scalars give the ABJM density in eq.~\eqref{sec2.1:eq8}. The new contributions
arise at the endpoints.

\begin{figure}[htbp]
  \centering
  \includegraphics{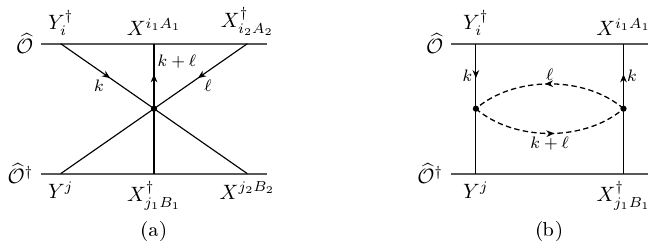}
\caption{Planar two-loop diagrams for mixing at the left endpoint, redrawn from figures~1 and~2 of ref.~\cite{Bai:2017jpe}. (a) A sextic scalar vertex
couples three sites. (b) A bifundamental fermion loop connects two Yukawa vertices. Horizontal bars mark the operator insertions. Solid and dashed lines
denote scalar and fermion propagators, respectively. }
  \label{fig:abjm-open-diagrams}
\end{figure}

Figure~\ref{fig:abjm-open-diagrams} shows the two diagrams that mix scalar indices at the left endpoint. A sextic scalar vertex couples $Y^\dagger$ to the
first $XX^\dagger$ pair. Two Yukawa vertices couple $Y^\dagger$ to the adjacent $X$ through a loop of bifundamental fermions. Gauge exchange and
wave-function renormalization contribute only to the coefficient of the identity.
\FloatBarrier
Write $|a,iA,jB\rangle=|Y^\dagger_a\,X^{iA}\,X^\dagger_{jB}\rangle$ for a local basis state at the left end. In this basis the two-loop calculation of
ref.~\cite{Bai:2017jpe} gives the scalar and Yukawa contributions in units of $\lambda^2$,
\begin{align}
 h_L^{\mathrm{sc}}|a,iA,jB\rangle
  &=\delta^A_B\sum_C |j,iC,aC\rangle-|j,iA,aB\rangle
    \nonumber\\
  &\quad-\tfrac14\delta^i_j\delta^A_B\sum_{r,C}|a,rC,rC\rangle
       +\tfrac12|a,iA,jB\rangle ,
       \label{sec2.2:eq4}\\
 h_L^{\mathrm{Yuk}}|a,iA,jB\rangle
  &=\delta^i_a\sum_r|r,rA,jB\rangle-\tfrac12|a,iA,jB\rangle .
       \label{sec2.2:eq5}
\end{align}
An analogous calculation gives the interaction at the right endpoint. Note that the third term in eq.~\eqref{sec2.2:eq4}, $-\tfrac14\mathsf K_{1,2^*}$, cancels the contribution $+\tfrac14\mathsf K_{1,2^*}$ from the bulk interactions. The same cancellation occurs at the right boundary. For $s=R,D$, let $\mathsf P^s$ and $\mathsf K^s$ denote the permutation and trace operators on the corresponding doublet spaces, with the conventions of eq.~\eqref{sec2.1:eq3}. The two boundary contributions to the mixing matrix then take the compact form
\begin{align}
 h_L&=\mathsf P^{*R}_{B_L^*,2^*}
          (\mathsf K^D_{1,2^*}-\mathsf I)+\mathsf K^{*R}_{B_L^*,1},
       \nonumber\\
 h_R&=\mathsf P^R_{N-1,B_R}
          (\mathsf K^D_{N-1,N^*}-\mathsf I)+\mathsf K^{*R}_{N^*,B_R}.
       \label{sec2.2:eq6}
\end{align}
The full planar two-loop anomalous dimension matrix is
\begin{equation}
 \Gamma^{(2)}=\lambda^2\!\left[
 \sum_{\ell=1}^{N-2} h_{\ell,\ell+1,\ell+2}+h_L+h_R+2\mathsf I
 \right],
 \label{sec2.2:eq7}
\end{equation}
where $h_{\ell,\ell+1,\ell+2}$ is the dimensionless bulk density in square brackets in eq.~\eqref{sec2.1:eq8}. The additive term $+2\mathsf I$ is fixed by
requiring $\Gamma^{(2)}$ to annihilate the state corresponding to the protected operator $Y^\dagger_2(X^{11}X^\dagger_{22})^L Y^1$.

\section{Integrability of the flavored ABJM spin chain from the algebraic Bethe ansatz}
\label{sec3}

In this section, we will establish the integrability of the open chain within the framework of the algebraic Bethe ansatz by constructing a transfer matrix that generates the two-loop anomalous dimension matrix in eq.~\eqref{sec2.2:eq7}.

\subsection{Basis transformation}\label{sec3.1}
To express the bulk density $h_{\ell,\ell+1,\ell+2}$ in the same notation as the boundary terms in eq.~\eqref{sec2.2:eq6}, we decompose each $SU(4)_R$ index in eq.~\eqref{sec2.1:eq8} into an $SU(2)_R$ index $i$ and an $SU(2)_D$ index $A$. The fields $X^{iA}$ and $X^\dagger_{iA}$ then correspond to the basis vectors $e_i\otimes e_A$ and $e^i\otimes e^A$, respectively. Since the fundamental representation of $SU(2)$ is equivalent to its dual, we can use the invariant antisymmetric tensor of each $SU(2)$ factor to express the bulk and boundary interactions in a common basis. For $s=R,D$, the intertwiners between $\mathbf 2_s$ and $\mathbf 2_s^*$ are given by
\begin{equation}
 \begin{aligned}
  \bar{\epsilon}_s
     &=\epsilon^{ab}e_a\otimes e_b
       \in\operatorname{Hom}(\mathbf 2_s^*,\mathbf 2_s), \quad 
     & \bar{\epsilon}_s e^b&=\epsilon^{ab}e_a,\\
  \underbar{$\epsilon$}_s
     &=\epsilon_{ab}e^a\otimes e^b
       \in\operatorname{Hom}(\mathbf 2_s,\mathbf 2_s^*), \quad
     & \underbar{$\epsilon$}_s e_b&=\epsilon_{ab}e^a ,
 \end{aligned}
 \label{sec3.1:eq1}
\end{equation}
where $\epsilon^{12}=-\epsilon_{12}=1$. With this convention the two maps are mutual inverses,
\begin{align}
\bar{\epsilon}_s\underbar{$\epsilon$}_s=\mathsf I_{\mathbf 2_s},\qquad
 \underbar{$\epsilon$}_s\bar{\epsilon}_s=\mathsf I_{\mathbf 2_s^*}.\label{sec3.1:eq2}
\end{align}
Using these intertwiners, we can write the trace and permutation operators in the common basis as
 \begin{align}
 &(\mathsf I\otimes \bar{\epsilon}_s)\,\mathsf K^s\,
              (\mathsf I\otimes \underbar{$\epsilon$}_s)
   =(\bar{\epsilon}_s\otimes\mathsf I)\,\mathsf K^{*s}\,
              (\underbar{$\epsilon$}_s\otimes\mathsf I)=\mathsf I-\mathsf P^s,\label{sec3.1:eq3}
       \\
 &(\bar{\epsilon}_s\otimes \bar{\epsilon}_s)\,\mathsf P^{*s}\,
              (\underbar{$\epsilon$}_s\otimes \underbar{$\epsilon$}_s)=\mathsf P^s .
       \label{sec3.1:eq4}
\end{align}
At a bulk site the change of basis acts on both doublet indices. The maps between the two bulk representations are therefore
\begin{align}
 \overline{C}=\bar{\epsilon}_R\otimes\bar{\epsilon}_D:V^*\to V,
 \qquad
 \underbar{$C$}=\underbar{$\epsilon$}_R\otimes\underbar{$\epsilon$}_D:V\to V^* .\label{sec3.1:eq5}
\end{align}
The invariant operators factorize as $\mathsf K=\mathsf K^R\mathsf K^D$, $\mathsf K^*=\mathsf K^{*R}\mathsf K^{*D}$, and $\mathsf P^*=\mathsf P^{*R}\mathsf
P^{*D}$. Applying the two bulk intertwiners gives
\begin{align}
 &(\mathsf I\otimes\overline{C})\,\mathsf K\,(\mathsf I\otimes\underbar{$C$})=(\overline{C}\otimes \mathsf I)\,\mathsf K^*\, (\underbar{$C$}\otimes \mathsf I)= (\mathsf I-\mathsf P^R)(\mathsf I-\mathsf P^D),\label{sec3.1:eq6}\\
 &(\overline{C}\otimes \overline{C})\,\mathsf P^*\, (\underbar{$C$}\otimes \underbar{$C$})=\mathsf P=\mathsf P^R \mathsf P^D.
 \label{sec3.1:eq7}
\end{align}
In the common basis, the four bulk $R$-matrices in eq.~\eqref{sec2.1:eq4} reduce to two forms, depending on whether sites $a$ and $b$ originally carried the same or conjugate representations,
\begin{align}
 R_{ab}(u)&=u\,\mathsf I+\mathsf P^R_{ab}\mathsf P^D_{ab}
      &&\text{(two like representations)},\nonumber\\
 S_{ab}(u)&=-(u+2)\,\mathsf I
       +(\mathsf I-\mathsf P^R_{ab})(\mathsf I-\mathsf P^D_{ab})
      &&\text{(a mixed pair)} .
 \label{sec3.1:eq8}
\end{align}
Applying the same transformation to the left and right boundary terms in eq.~\eqref{sec2.2:eq6}, we obtain
\begin{align}
 \widetilde h_L&=\mathsf I-\mathsf P^R_{B_L,1}
             -\mathsf P^R_{B_L,2}\mathsf P^D_{1,2},\nonumber\\
 \widetilde h_R&=\mathsf I-\mathsf P^R_{N,B_R}
             -\mathsf P^R_{N-1,B_R}\mathsf P^D_{N-1,N}.
 \label{sec3.1:eq9}
\end{align}
Taking the tensor product of these local transformations gives the change of basis for the full open chain,
\begin{equation}
 \begin{aligned}
 U&=\bar{\epsilon}_{R,B_L^*}\otimes
       \left[\bigotimes_{j=1}^{L}
          \bigl(\mathsf I_{2j-1}\otimes\overline{C}_{(2j)^*}\bigr)\right]
       \otimes\mathsf I_{B_R},\\
 U&:\mathcal H_{\mathrm{open}}\longrightarrow
       \mathbf 2_R\otimes V^{\otimes N}\otimes\mathbf 2_R,
       \qquad N=2L .
 \end{aligned}
 \label{sec3.1:eq10}
\end{equation}
Here $\bar{\epsilon}_{R,B_L^*}$ maps $\mathbf 2_R^*$ to $\mathbf 2_R$ at the left boundary, while $\overline{C}_{(2j)^*}$ maps $V^*$ to $V$ at each even bulk site. The inverse transformation $U^{-1}$ is obtained by replacing $\bar{\epsilon}_R$ and $\overline C$ with $\underbar{$\epsilon$}_R$ and $\underbar{$C$}$, respectively. In the common basis, an operator $\hat T$ takes the form $U\hat T U^{-1}$.

We now outline our strategy for proving integrability. We will first construct the boundary reflection matrices and the corresponding double row transfer matrices $t(u)$ in the original basis. To compare the resulting Hamiltonian with the field theory calculation, we apply the same similarity transformation to the anomalous dimension matrix and the transfer matrix,
\begin{align}
\widetilde\Gamma^{(2)}=U\Gamma^{(2)}U^{-1},\qquad \widetilde t(u)=U t(u) U^{-1}.\label{sec3.1:eq11}
\end{align}
We will show that $-\lambda^2$ times the logarithmic derivative of $\widetilde t(u)$ at $u=0$ reproduces $\widetilde\Gamma^{(2)}$ up to an additive
multiple of the identity. Since $U$ is independent of $u$, conjugating back gives the same relation between $t(u)$ and the field-theory matrix
$\Gamma^{(2)}$. This identifies $\Gamma^{(2)}$ as one of the conserved charges generated by $t(u)$, thereby establishing the integrability of the flavored ABJM chain at two loops.

\subsection{Soliton non-preserving boundary reflection matrices}\label{sec3.2}

\begin{figure}[!hb]
\centering
  \includegraphics{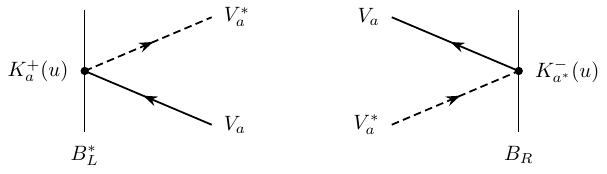}
\caption{SNP reflection at the two boundaries. Following the arrows from the lower to the upper leg, $K^+_a$ maps $V_a$ to $V_a^*$ at the left endpoint,
whereas $K^-_{a^*}$ maps $V_a^*$ to $V_a$ at the right endpoint. The vertical lines carry the boundary doublets $\mathbf 2_R^*$ and $\mathbf 2_R$, respectively.}
\label{fig:snp}
\end{figure}

As shown in eq.~\eqref{sec2.2:eq6}, each boundary $R$-spin couples to two neighboring bulk sites, one in the fundamental representation $V$ and the other in the antifundamental representation $V^*$. This suggests considering soliton non-preserving (SNP) reflection, which interchanges the fundamental and antifundamental auxiliary representations~\cite{Arnaudon:2004sd,Liu:2026fxi}. To incorporate the boundary degrees of freedom, we further require the $K$-matrices to be operator-valued, with entries acting on the corresponding boundary spaces~\cite{Zhou_1999}. With the orientations shown in figure~\ref{fig:snp}, the left and right reflection matrices act as
\begin{align}
 K^-_{a^*}(u)&:\ V_a^*\otimes\mathbf 2_R\longrightarrow V_a\otimes\mathbf 2_R,
 &K^+_a(u)&:\ V_a\otimes\mathbf 2_R^*\longrightarrow V_a^*\otimes\mathbf 2_R^* . \label{sec3.2:eq1}
\end{align}

We first factor out the charge conjugation matrices $\overline C$ and $\underbar{$C$}$ defined in eq.~\eqref{sec3.1:eq5}, which account for the change of auxiliary representation under SNP reflection. The auxiliary and boundary $R$-spins then transform in the same representation of $SU(2)_R$, and their invariant interaction can be written as a linear combination of the identity and the permutation operator. The most general invariant ansatz for the $K$-matrices thus reads
\begin{align}
 K^-_{a^*}(u)&=k^-_a(u)(\overline C_{a^*}\otimes\mathsf I_{B_R}),\qquad k^-_a(u)=f(u)\mathsf I+g(u)\mathsf P^R_{a,B_R}, \label{sec3.2:eq2}\\
 K^+_a(u)&=k^+_{a^*}(u)(\underbar{$C$}_a\otimes\mathsf I_{B_L^*}),\qquad k^+_{a^*}(u)=p(u)\mathsf I+q(u)\mathsf P^{*R}_{a^*,B_L^*}. \label{sec3.2:eq3}
\end{align}
The four functions $f$, $g$, $p$ and $q$ can be determined, up to an overall normalization at each boundary, by solving the reflection equation (referred to as the BYBE in the introduction) and the dual reflection equation. At the right boundary, $K^-_{a^*}(u)$ satisfies the SNP reflection equation,
\begin{align}
 R_{12}(u-v)K^-_{1^*}(u)R_{2\,1^*}(u+v)K^-_{2^*}(v)=K^-_{2^*}(v)R_{1\,2^*}(u+v)K^-_{1^*}(u)R_{2^*1^*}(u-v). \label{sec3.2:eq4}
\end{align}
Substituting the ansatz in eq.~\eqref{sec3.2:eq2} and transforming to the common basis with $\overline C_{1^*}\otimes\overline C_{2^*}$, we obtain the reflection equation on $V_1\otimes V_2\otimes\mathbf 2_R$,
\begin{equation}
 R_{12}(u-v)k^-_1(u)S_{21}(u+v)k^-_2(v)=k^-_2(v)S_{12}(u+v)k^-_1(u)R_{21}(u-v). \label{sec3.2:eq5}
\end{equation}
The bulk matrices $R_{12}(u)$ and $S_{12}(u)$ are given in eq.~\eqref{sec3.1:eq8}. A simple way to solve this reflection equation is to notice that $\mathsf P^D_{12}$ commutes with every factor on both sides of eq.~\eqref{sec3.2:eq5}. Its two eigenspaces are therefore invariant under these factors, and the reflection equation simplifies on each eigenspace.
\begin{itemize}
\item On $V_{\lambda=1}=\{v\in V_a\otimes V_b\mid\mathsf P^D_{ab}v=v\}$, we may set $\mathsf P^D_{ab}=\mathsf I$, so the bulk matrices reduce to
    \begin{align}
    S_{ab}(u)=-(u+2)\mathsf I,\quad R_{ab}(u)=u+\mathsf P^R_{ab}. \label{sec3.2:eq6}
\end{align}
Substituting these expressions into eq.~\eqref{sec3.2:eq5} and collecting terms gives
    \begin{align}
    \Big[-f(u)g(v)+f(v)g(u)+(u-v)g(u)g(v)\Big]\bigl[\mathsf P^R_{1,B_R},\mathsf P^R_{2,B_R}\bigr]=0. \label{sec3.2:eq7}
\end{align}
Since the permutation term describes the interaction between the auxiliary and boundary $R$-spins, we require $g(u)\not\equiv 0$. Introducing the ratio $r(u)=f(u)/g(u)$, we obtain from eq.~\eqref{sec3.2:eq7}
    \begin{align}
    r(u)=\frac{f(u)}{g(u)},\qquad r(u)-r(v)=u-v,\qquad r(u)=u+c. \label{sec3.2:eq8}
\end{align}
The reflection equation in this sector thus fixes $k^-_a(u)$ up to an arbitrary constant $c$ and an overall factor $g(u)$,
    \begin{align}
    k^-_a(u)=g(u)(u+c+\mathsf P^R_{a,B_R}). \label{sec3.2:eq9}
\end{align}
\item On $V_{\lambda=-1}=\{v\in V_a\otimes V_b\mid\mathsf P^D_{ab}v=-v\}$, setting $\mathsf P^D_{ab}=-\mathsf I$ gives
     \begin{align}
    S_{ab}(u)=-u\mathsf I-2 \mathsf P^R_{ab},\quad R_{ab}(u)=u-\mathsf P^R_{ab}. \label{sec3.2:eq10}
\end{align}
With $k^-_a(u)$ as in eq.~\eqref{sec3.2:eq9}, the reflection equation becomes
    \begin{equation}
    \begin{aligned}
    &(u-v-\mathsf P^R_{12})(u+c+\mathsf P^R_{1,B_R})(-u-v-2\mathsf P^R_{12})(v+c+\mathsf P^R_{2,B_R})\\
    &\quad=(v+c+\mathsf P^R_{2,B_R})(-u-v-2\mathsf P^R_{12})(u+c+\mathsf P^R_{1,B_R})(u-v-\mathsf P^R_{12}).
    \end{aligned} \label{sec3.2:eq11}
\end{equation}
Expanding both sides and taking their difference gives
    \begin{align}
    4c(u-v)[\mathsf P^R_{12},\mathsf P^R_{1,B_R}]=0\quad \Rightarrow \quad c=0. \label{sec3.2:eq12}
\end{align}
With the normalization $g(u)=1$, the right reflection matrix is therefore
    \begin{align}
    k^-_a(u)=u+\mathsf P^R_{a,B_R},\qquad K^-_{a^*}(u)=(u+\mathsf P^R_{a,B_R})(\overline{C}_{a^*}\otimes \mathsf I_{B_R}). \label{sec3.2:eq13}
\end{align}
  \end{itemize}
To obtain the left boundary reflection matrix, we use the crossing transformation, which maps the SNP reflection equation~\eqref{sec3.2:eq5} to its dual~\cite{Sklyanin:1988yz,Arnaudon:2004sd,Liu:2026fxi}. In the common basis, this transformation takes the form
\begin{equation}
 k_a(u)\longmapsto\bigl[k_a(-u-2)\bigr]^{c_a},\qquad
 M^{c_a}=\overline C_a M^{t_a}\underbar{$C$}_a ,
 \label{sec3.2:eq14}
\end{equation}
where $t_a$ denotes transposition in the auxiliary space. Noting that $(\mathsf P^R_{a,B_R})^{c_a}=\mathsf I-\mathsf P^R_{a,B_R}$, we obtain from eq.~\eqref{sec3.2:eq13} a solution of the dual reflection equation,
\begin{equation}
 k^+_a(u)=-\bigl[k^-_a(-u-2)\bigr]^{c_a}\big|_{B_R\to B_L}
          =(u+1)\mathsf I+\mathsf P^R_{a,B_L}.
 \label{sec3.2:eq15}
\end{equation}
Returning to the original basis, we find
\begin{equation}
 K^+_a(u)=\bigl[(u+1)\mathsf I+\mathsf P^{*R}_{a^*,B_L^*}\bigr]
              (\underbar{$C$}_a\otimes\mathsf I_{B_L^*}).
 \label{sec3.2:eq16}
\end{equation}

\subsection{Soliton non-preserving double-row monodromy and transfer matrices}\label{sec3.3}

\begin{figure}[!htb]
 \centering
 \includegraphics[width=.72\linewidth]{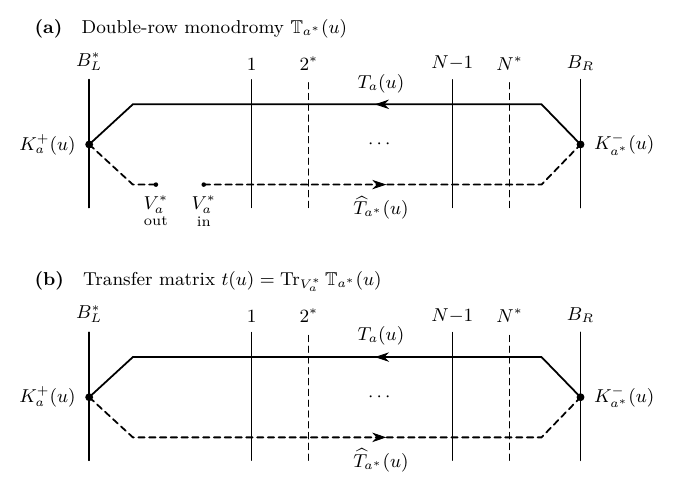}
 \caption{The SNP double row for $N=2L$ bulk sites. In (a) the lower dashed line carries $V_a^*$ towards $B_R$, and the upper solid line carries $V_a$ back
to $B_L^*$. Joining the two open ends of the lower line gives the auxiliary trace in (b). The vertical lines denote physical spaces.}
 \label{fig:double-row}
\end{figure}

We now turn to the construction of the transfer matrix for the flavored ABJM chain. Recall that the Hamiltonian of the periodic ABJM chain is generated by the product of the two transfer matrices defined in eqs.~\eqref{sec2.1:eq6} and~\eqref{sec2.1:eq7}, with fundamental and antifundamental auxiliary spaces, respectively. A distinctive feature of our open chain is that a single double row transfer matrix suffices to generate the full Hamiltonian. As illustrated in figure~\ref{fig:double-row}, we construct this transfer matrix by combining the two single row monodromy matrices with the SNP reflection matrices and taking the trace over $V_a^*$.

Concretely, the two monodromy matrices corresponding to the upper and lower rows in figure~\ref{fig:double-row} are given, respectively, by
\begin{align}
 T_a(u)&=R_{a1}(u)R_{a,2^*}(u)\cdots R_{a,N-1}(u)R_{a,N^*}(u), \label{sec3.3:eq1}\\
 \widehat T_{a^*}(u)&=R_{N^*,a^*}(u)R_{N-1,a^*}(u)\cdots R_{2^*,a^*}(u)R_{1,a^*}(u). \label{sec3.3:eq2}
\end{align}
Inserting the two boundary reflection matrices gives the double-row monodromy matrix
\begin{equation}
 \mathbb T_{a^*}(u)=K^+_a(u)T_a(u)K^-_{a^*}(u)\widehat T_{a^*}(u)
 \in\operatorname{End}\!\left(V_a^*\otimes\mathcal H_{\mathrm{open}}\right).
 \label{sec3.3:eq3}
\end{equation}
Taking the trace over the auxiliary space gives the transfer matrix
\begin{equation}
 t(u)=\operatorname{Tr}_{V_a^*}\mathbb T_{a^*}(u)
     =\operatorname{Tr}_{V_a^*}\!\left[K^+_a(u)T_a(u)K^-_{a^*}(u)\widehat T_{a^*}(u)\right].
 \label{sec3.3:eq4}
\end{equation}
The commutativity relation $[t(u),t(v)]=0$ follows from the bulk Yang--Baxter equations together with the SNP reflection equation~\cite{Arnaudon:2004sd,Liu:2026fxi,Sklyanin:1988yz}.

We now apply the global similarity transformation $U$ to the double-row monodromy matrix $\mathbb T_{a^*}(u)$. Its single-row monodromy matrices and
boundary reflection matrices transform as
\begin{equation}
\begin{aligned}
 U T_a(u) U^{-1}&=M_a(u), &
 U\widehat T_{a^*}(u)U^{-1}&=\underbar{$C$}_a\widehat M_a(u)\overline C_{a^*},\label{sec3.3:eq5-6}\\
 U K^+_a(u)U^{-1}&=\underbar{$C$}_a k^+_a(u), &
 U K^-_{a^*}(u)U^{-1}&=k^-_a(u)\overline C_{a^*},
\end{aligned}
\end{equation}
where
\begin{align}
 M_a(u)&=R_{a1}(u)S_{a2}(u)\cdots R_{a,N-1}(u)S_{aN}(u), \label{sec3.3:eq7}\\
 \widehat M_a(u)&=R_{Na}(u)S_{N-1,a}(u)\cdots R_{2a}(u)S_{1a}(u). \label{sec3.3:eq8}
\end{align}
Substituting the above expressions into eq.~\eqref{sec3.3:eq3} and using $\overline C_{a^*}\underbar{$C$}_a=\mathsf I_{V_a}$, we obtain
\begin{equation}
 U\mathbb T_{a^*}(u)U^{-1}
 =\underbar{$C$}_a\,k^+_a(u)M_a(u)k^-_a(u)\widehat M_a(u)\,\overline C_{a^*}.
 \label{sec3.3:eq9}
\end{equation}
We thus obtain the transfer matrix on $\mathbf 2_R\otimes V^{\otimes N}\otimes\mathbf 2_R$ in the form
\begin{equation}
 \widetilde t(u)=U t(u)U^{-1}
 =\operatorname{Tr}_{V_a}\!\left[k^+_a(u)M_a(u)k^-_a(u)\widehat M_a(u)\right].
 \label{sec3.3:eq10}
\end{equation}
Recalling $k^+_a(u)=(u+1)\mathsf I+\mathsf P^R_{a,B_L}$ and $k^-_a(u)=u\mathsf I+\mathsf P^R_{a,B_R}$ from eqs.~\eqref{sec3.2:eq15} and~\eqref{sec3.2:eq13},
together with the expressions for $R_{ab}(u)$ and $S_{ab}(u)$ in eq.~\eqref{sec3.1:eq8}, we see that every factor in eq.~\eqref{sec3.3:eq10} can be expressed in
terms of permutations of $SU(2)$ doublets. This significantly simplifies the subsequent calculations.

\subsection{Recovering the field-theory Hamiltonian}
To recover the open spin chain Hamiltonian, we evaluate the logarithmic derivative of $\widetilde t(u)$ at $u=0$. $\widetilde t(u)$  at $u=0$ is
\begin{align}
 \widetilde t(0)={}&-3\bigl[S_{1,2}(0)\mathsf P_{1,3}S_{1,4}(0)\cdots\mathsf P_{1,N-1}S_{1,N}(0)\bigr]\mathsf P^R_{1,B_R} \nonumber\\
 &\quad\times\bigl[\mathsf P_{1,N}S_{1,N-1}(0)\cdots S_{1,3}(0)\mathsf P_{1,2}\bigr]\mathsf P^R_{1,B_L}. \label{sec3.4:eq1}
\end{align}
Since $S_{ij}(0)^2=4\mathsf I$,  $\widetilde t(0)$ is invertible. Differentiating eq.~\eqref{sec3.3:eq10} with respect to $u$ and setting $u=0$ gives
\begin{equation}
 \widetilde t'(0)=\Delta_1+\Delta_2+\Delta_3+\Delta_4, \label{sec3.4:eq2}
\end{equation}
where
\begin{align}
 \Delta_1 &= \operatorname{Tr}_{V_a}\!\bigl[(k_a^+)'(0)M_a(0)k_a^-(0)\widehat M_a(0)\bigr], \label{sec3.4:eq3}\\
 \Delta_2 &= \operatorname{Tr}_{V_a}\!\bigl[k_a^+(0)M_a'(0)k_a^-(0)\widehat M_a(0)\bigr], \label{sec3.4:eq4}\\
 \Delta_3 &= \operatorname{Tr}_{V_a}\!\bigl[k_a^+(0)M_a(0)(k_a^-)'(0)\widehat M_a(0)\bigr], \label{sec3.4:eq5}\\
 \Delta_4 &= \operatorname{Tr}_{V_a}\!\bigl[k_a^+(0)M_a(0)k_a^-(0)\widehat M_a'(0)\bigr]. \label{sec3.4:eq6}
\end{align}
For the above four contributions to the logarithmic derivative, a lengthy but straightforward calculation gives
\begin{align}
 \Delta_1\widetilde t(0)^{-1}
 &=\tfrac16\bigl[\mathsf P^R_{1,B_L}+\mathsf P^R_{2,B_L}+(\mathsf P^R_{2,B_L}-\mathsf P^R_{1,B_L})\mathsf P^D_{1,2}\bigr], \label{sec3.4:eq7}\\[3pt]
 \Delta_2\widetilde t(0)^{-1}
 &=\left(\tfrac N4-\tfrac16\right)\mathsf I+\tfrac13\bigl[2\mathsf P^R_{1,B_L}-\mathsf P^R_{2,B_L}
           +(\mathsf P^R_{1,B_L}+2\mathsf P^R_{2,B_L})\mathsf P^D_{1,2}\bigr] \nonumber\\
 &\quad+\sum_{\substack{1\le j\le N-2\\ j\ \mathrm{odd}}}\mathsf P^R_{j,j+2}\mathsf P^D_{j,j+2}
       \Bigl[\mathsf I-\tfrac12(\mathsf I-\mathsf P^R_{j,j+1})(\mathsf I-\mathsf P^D_{j,j+1}) \nonumber\\
 &\hspace{43mm}{}-\tfrac12(\mathsf I-\mathsf P^R_{j+1,j+2})(\mathsf I-\mathsf P^D_{j+1,j+2})\Bigr] \nonumber\\
 &\quad+\tfrac14\bigl[(\mathsf I-\mathsf P^R_{1,2})(\mathsf I-\mathsf P^D_{1,2})
                   -(\mathsf I-\mathsf P^R_{N-1,N})(\mathsf I-\mathsf P^D_{N-1,N})\bigr], \label{sec3.4:eq8}
\end{align}
\begin{align}
 \Delta_3\widetilde t(0)^{-1}
 &=\tfrac12\bigl[\mathsf P^R_{N-1,B_R}+\mathsf P^R_{N,B_R}+(\mathsf P^R_{N-1,B_R}-\mathsf P^R_{N,B_R})\mathsf P^D_{N-1,N}\bigr], \label{sec3.4:eq9}\\[3pt]
 \Delta_4\widetilde t(0)^{-1}
 &=\left(\tfrac N4-\tfrac16\right)\mathsf I+\tfrac16\bigl[\mathsf P^R_{1,B_L}+\mathsf P^R_{2,B_L}
           +(\mathsf P^R_{2,B_L}-\mathsf P^R_{1,B_L})\mathsf P^D_{1,2}\bigr] \nonumber\\
 &\quad+\tfrac12\bigl[\mathsf P^R_{N,B_R}-\mathsf P^R_{N-1,B_R}+(\mathsf P^R_{N-1,B_R}+\mathsf P^R_{N,B_R})\mathsf P^D_{N-1,N}\bigr] \nonumber\\
 &\quad+\sum_{\substack{1\le j\le N-2\\ j\ \mathrm{even}}}\mathsf P^R_{j,j+2}\mathsf P^D_{j,j+2}
       \Bigl[\mathsf I-\tfrac12(\mathsf I-\mathsf P^R_{j,j+1})(\mathsf I-\mathsf P^D_{j,j+1}) \nonumber\\
 &\hspace{43mm}{}-\tfrac12(\mathsf I-\mathsf P^R_{j+1,j+2})(\mathsf I-\mathsf P^D_{j+1,j+2})\Bigr] \nonumber\\
 &\quad+\tfrac14\bigl[(\mathsf I-\mathsf P^R_{N-1,N})(\mathsf I-\mathsf P^D_{N-1,N})
                   -(\mathsf I-\mathsf P^R_{1,2})(\mathsf I-\mathsf P^D_{1,2})\bigr]. \label{sec3.4:eq10}
\end{align}
Adding the four terms and using eqs.~\eqref{sec2.1:eq8} and~\eqref{sec3.1:eq9}, we find
\begin{equation}
 \widetilde t'(0)\widetilde t(0)^{-1}
 =\left(\frac{3N}{2}-\frac13\right)\mathsf I-U\!\left(\sum_{j=1}^{N-2}h_{j,j+1,j+2}+h_L+h_R\right)\!U^{-1}. \label{sec3.4:eq11}
\end{equation}
Transforming back to the original basis and restoring the additive constant $2\lambda^2\mathsf I$ in eq.~\eqref{sec2.2:eq7}, we obtain
\begin{equation}
 \Gamma^{(2)}=-\lambda^2 t'(0)t(0)^{-1}+\lambda^2\left(\frac{3N}{2}+\frac53\right)\mathsf I,\qquad N=2L. \label{sec3.4:eq12}
\end{equation}
The resulting transfer matrix thus generates the full planar two-loop anomalous dimension matrix obtained from field theory. This completes our proof of the integrability of the flavored ABJM open chain within the framework of the algebraic Bethe ansatz.

\section{Spectrum of the flavored ABJM spin chain model}
\label{sec4}
Having established the integrability of the open spin chain, we now turn to its spectrum. In this section, we will combine the nested algebraic Bethe ansatz with the analytic Bethe ansatz to determine the transfer matrix eigenvalues for both the reference state and the excited states, from which we will derive the corresponding Bethe equations.

\subsection{Symmetry of the model}

In the common basis, each of the $N=2L$ bulk sites carries both an $R$-spin and a $D$-spin, while each boundary site carries only an $R$-spin. We define the $z$ components of the total $D$- and $R$-spins as
\begin{equation}
 S_D^z=\sum_{j=1}^N s^z_{D,j},\qquad S_R^z=s^z_{R,B_L}+\sum_{j=1}^N s^z_{R,j}+s^z_{R,B_R},
 \label{sec4.1:eq1}
\end{equation}
where $s^z=\sigma^z/2$ for each spin. For $\chi=R,D$, the permutation operator $\mathsf P^\chi_{aj}$ commutes with $s^z_{\chi,a}+s^z_{\chi,j}$, and hence so do the bulk matrices $R_{aj}(u)$ and $S_{aj}(u)$ in eq.~\eqref{sec3.1:eq8}. Similarly, since each boundary $K$-matrix is a linear combination of the identity and $\mathsf P^R_{a,B}$, it commutes with both $s^z_{R,a}+s^z_{R,B}$ and $s^z_{D,a}$, where $B=B_L,B_R$. It follows that the product of operators inside the trace in eq.~\eqref{sec3.3:eq10} commutes with $s^z_{\chi,a}+S^z_\chi$. Taking the auxiliary trace and using its cyclicity, we obtain
\begin{equation}
 [\widetilde t(u),S_R^z]=[\widetilde t(u),S_D^z]=0.
 \label{sec4.1:eq2}
\end{equation}

The magnetic quantum numbers of the $R$- and $D$-spins are therefore separately conserved, so the open chain possesses at least a $U(1)_R\times U(1)_D$ symmetry and admits a reference state for the conventional algebraic Bethe ansatz. We would like to emphasize that magnetization is generally no longer conserved in open chains with non-diagonal reflection matrices, in which case one may resort to the off-diagonal Bethe ansatz~\cite{Cao:2013nza,Cao:2013qxa,Cao:2013cja}. Fortunately, although the $K$-matrices in our model are operator-valued and act on additional internal degrees of freedom, the boundary interactions preserve both $U(1)$ symmetries, allowing us to work within the conventional framework.

The same permutation argument holds for the $x$ and $y$ components of each spin, so the transfer matrix has the full $SU(2)_R\times SU(2)_D$ symmetry,
\begin{equation}
 [\widetilde t(u),S_R^\alpha]=[\widetilde t(u),S_D^\alpha]=0,\qquad \alpha=x,y,z,
 \label{sec4.1:eq3}
\end{equation}
In what follows, we label the common eigenspaces of $S_D^z$ and $S_R^z$ by $(N_D,N_R)$, where $N_D$ and $N_R$ denote the numbers of down spins of each type, respectively. With the two boundary $R$-spins included in the counting, the corresponding magnetic quantum numbers are $m_D=N/2-N_D$ and $m_R=(N+2)/2-N_R$. The transfer matrix preserves each sector $\mathcal H_{N_D,N_R}$ in the decomposition
\begin{equation}
 \mathbf 2_R\otimes V^{\otimes N}\otimes\mathbf 2_R
 =\bigoplus_{N_D=0}^{N}\bigoplus_{N_R=0}^{N+2}\mathcal H_{N_D,N_R},\qquad
 \dim\mathcal H_{N_D,N_R}=\binom{N}{N_D}\binom{N+2}{N_R}.
 \label{sec4.1:eq4}
\end{equation}

\subsection{The reference state and its eigenvalue}

We choose as our reference state the fully polarized state with all $R$- and $D$-spins up, including the two boundary $R$-spins,
\begin{equation}
 |\Omega\rangle=|\uparrow\rangle_{B_L}\otimes\left(\bigotimes_{j=1}^N|\uparrow_R\uparrow_D\rangle_j\right)\otimes|\uparrow\rangle_{B_R},
 \qquad N=2L. \label{sec4.2:eq1}
\end{equation}
We now calculate the eigenvalue of $\widetilde t(u)$ on the reference state. To this end, we evaluate the double row in eq.~\eqref{sec3.3:eq10} recursively, starting from the right boundary and adding one bulk site at a time. At each step, the resulting matrix is upper triangular in the auxiliary space when acting on the corresponding fully polarized state. In the ordered auxiliary basis $(\uparrow\uparrow,\uparrow\downarrow,\downarrow\uparrow,\downarrow\downarrow)_{R,D}$, the right boundary matrix $X_a^{(0)}=k^-_a(u)$ acts on $|\Omega_0\rangle=|\uparrow\rangle_{B_R}$ as
\begin{equation}
 X_a^{(0)}|\Omega_0\rangle=
 \begin{pmatrix}
 (u+1)|\uparrow\rangle & 0 & |\downarrow\rangle & 0\\
 0 & (u+1)|\uparrow\rangle & 0 & |\downarrow\rangle\\
 0 & 0 & u|\uparrow\rangle & 0\\
 0 & 0 & 0 & u|\uparrow\rangle
 \end{pmatrix}_{\!a}, \label{sec4.2:eq2}
\end{equation}
where $|\uparrow\rangle$ and $|\downarrow\rangle$ denote the two basis states of the boundary $R$-spin at $B_R$.

\begin{figure}[!htbp]
 \centering
 \includegraphics[width=.88\linewidth]{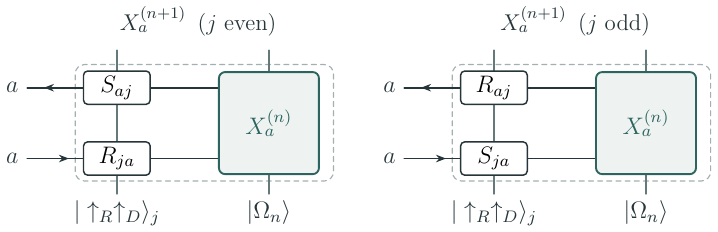}
 \caption{One step of the induction at site $j=N-n$. The shaded block is the inner operator $X_a^{(n)}$ and the dashed outline encloses $X_a^{(n+1)}$.
 The auxiliary arrows run from the lower leg to the upper leg. The sites are added in the order $N,N-1,\ldots,1$.}
 \label{fig:reference-state}
\end{figure}

Let $X_a^{(n)}$ denote the double row constructed from $k^-_a(u)$ and the $n$ bulk sites closest to the right boundary $B_R$, and let $|\Omega_n\rangle$ be the fully polarized state of these $n+1$ sites. We assume that at the $n$th step,
\begin{equation}
 X_a^{(n)}|\Omega_n\rangle=
 \begin{pmatrix}
 f_1^{(n)}|\Omega_n\rangle & * & * & *\\
 0 & f_2^{(n)}|\Omega_n\rangle & 0 & *\\
 0 & 0 & f_3^{(n)}|\Omega_n\rangle & *\\
 0 & 0 & 0 & f_4^{(n)}|\Omega_n\rangle
 \end{pmatrix}_{\!a}, \label{sec4.2:eq3}
\end{equation}
where the asterisks denote states with one or more spins flipped. At the next step, we add the bulk site $j=N-n$, so that $|\Omega_{n+1}\rangle=|\uparrow_R\uparrow_D\rangle_j\otimes|\Omega_n\rangle$. As illustrated in figure~\ref{fig:reference-state}, we obtain $X_a^{(n+1)}$ by multiplying $X_a^{(n)}$ from the left and right by the two bulk matrices associated with site $j$.

Using eq.~\eqref{sec3.1:eq8}, we find
\begin{equation}
 \begin{aligned}
 X_a^{(n+1)}&=\begin{cases}
  S_{aj}(u)X_a^{(n)}R_{ja}(u), & j\ \text{even},\\
  R_{aj}(u)X_a^{(n)}S_{ja}(u), & j\ \text{odd},
 \end{cases}\\[3pt]
 X_a^{(n+1)}|\Omega_{n+1}\rangle&=
 \begin{pmatrix}
 f_1^{(n+1)}|\Omega_{n+1}\rangle & * & * & *\\
 0 & f_2^{(n+1)}|\Omega_{n+1}\rangle & 0 & *\\
 0 & 0 & f_3^{(n+1)}|\Omega_{n+1}\rangle & *\\
 0 & 0 & 0 & f_4^{(n+1)}|\Omega_{n+1}\rangle
 \end{pmatrix}_{\!a}.
 \end{aligned} \label{sec4.2:eq4}
\end{equation}
Both orderings preserve the upper triangular form in eq.~\eqref{sec4.2:eq3} and lead to the same recursion relations for the diagonal entries,
\begin{equation}
 \begin{aligned}
 f_1^{(n+1)}&=-(u+1)(u+2)f_1^{(n)}, & f_2^{(n+1)}&=-u(u+2)f_2^{(n)},\\
 f_3^{(n+1)}&=-u(u+2)f_3^{(n)}, & f_4^{(n+1)}&=f_1^{(n)}-u(u+1)f_4^{(n)},
 \end{aligned} \label{sec4.2:eq5}
\end{equation}
with the initial conditions $(f_1^{(0)},f_2^{(0)},f_3^{(0)},f_4^{(0)})=(u+1,u+1,u,u)$ given by eq.~\eqref{sec4.2:eq2}.

After $N$ steps, we arrive at $X_a^{(N)}=M_a(u)k^-_a(u)\widehat M_a(u)$. To complete the construction, we include the left boundary reflection matrix $k^+_a(u)$, whose action on $|\uparrow\rangle_{B_L}$ is
\begin{equation}
 k^+_a(u)|\uparrow\rangle_{B_L}=
 \begin{pmatrix}(u+2)|\uparrow\rangle_{B_L}&|\downarrow\rangle_{B_L}\\ 0&(u+1)|\uparrow\rangle_{B_L}\end{pmatrix}_{\!a_R}\otimes\mathsf I_{a_D}.
 \label{sec4.2:eq6}
\end{equation}
Thus $k^+_a(u)X_a^{(N)}$ remains upper triangular in the auxiliary space when acting on the reference state $|\Omega\rangle=|\uparrow\rangle_{B_L}\otimes|\Omega_N\rangle$. Taking the auxiliary trace and solving the recursion relations in eq.~\eqref{sec4.2:eq5} for $N=2L$, we obtain $\widetilde t(u)|\Omega\rangle=\Lambda_0(u)|\Omega\rangle$, with
\begin{equation}
 \begin{aligned}
 \Lambda_0(u)&=(u+2)\bigl(f_1^{(N)}+f_2^{(N)}\bigr)+(u+1)\bigl(f_3^{(N)}+f_4^{(N)}\bigr)\\
 &=(u+1)\left(u+\tfrac32\right)\bigl[(u+1)(u+2)\bigr]^N+2(u+1)^2\bigl[u(u+2)\bigr]^N\\
 &\quad+(u+1)\left(u+\tfrac12\right)\bigl[u(u+1)\bigr]^N .
 \end{aligned} \label{sec4.2:eq7}
\end{equation}

\subsection{Excited states and the nested/analytical Bethe ansatz}
We now turn to the spectrum of excited states. Following the nested algebraic Bethe ansatz, we organize the $D$- and $R$-excitations into two levels. At the first level, we consider only $D$-excitations with all $R$-spins up. The spectral problem then reduces to that of the periodic spin-$\tfrac12$ Heisenberg XXX chain. At the second level, we use the analytic Bethe ansatz to incorporate $R$-excitations through a minimal dressing of the transfer matrix eigenvalues obtained at the first level.

\subsubsection{Nested ABA and the first-level excitations}
In the decomposition~\eqref{sec4.1:eq4}, states with only $D$-excitations belong to the invariant subspace $\mathcal H_D=\bigoplus_{m=0}^N\mathcal H_{m,0}\simeq\mathbf 2_D^{\otimes N}$, where all physical $R$-spins are up. We choose the following basis for $\mathcal H_D$,
\begin{equation}
 |s_1\cdots s_N\rangle_D=|\uparrow\rangle_{B_L}\otimes\left(\bigotimes_{j=1}^{N}|\uparrow_R s_j\rangle_j\right)\otimes|\uparrow\rangle_{B_R},
 \qquad s_j\in\{\uparrow_D,\downarrow_D\}. \label{sec4.3.1:eq1}
\end{equation}
To evaluate the transfer matrix $\widetilde t_D(u)=\widetilde t(u)|_{\mathcal H_D}$, we write $X_a^{(N)}(u)$ as a $2\times 2$ block matrix in the auxiliary $R$-spin basis,
\begin{equation}
 X_a^{(N)}(u)=M_a(u)k^-_a(u)\widehat M_a(u)=\begin{pmatrix} A(u)&B(u)\\ C(u)&D(u)\end{pmatrix}_{\!a_R}.
 \label{sec4.3.1:eq2}
\end{equation}
Each block acts on the auxiliary $D$-spin space $b=a_D$ as well as on the bulk and right boundary sites. As all $R$-spins are up in $\mathcal H_D$, the raising operator $C(u)$ annihilates every state in this subspace. Using eq.~\eqref{sec4.2:eq6} for the left boundary reflection matrix and taking the trace over $a_R$, we obtain
\begin{equation}
 \widetilde t_D(u)=(u+2)\operatorname{Tr}_b A(u)+(u+1)\operatorname{Tr}_b D(u). \label{sec4.3.1:eq3}
\end{equation}

To evaluate $A(u)$ on $\mathcal H_D$, we take the auxiliary $R$-spin to be up as well. All $R$-spin permutations then act as the identity, so $R_{aj}(u)$ reduces to $r_{bj}(u)=u\mathsf I+\mathsf P^D_{bj}$, while $S_{aj}(u)$ and $k^-_a(u)$ reduce to $-(u+2)\mathsf I$ and $(u+1)\mathsf I$, respectively. Collecting the scalar factors from both rows and the right boundary, we obtain
\begin{equation}
 \begin{aligned}
 A(u)\big|_{\mathcal H_D}&=(u+1)(u+2)^N T_b(u),\\
 T_b(u)&=r_{b1}(u)r_{b3}(u)\cdots r_{b,N-1}(u)\,r_{bN}(u)r_{b,N-2}(u)\cdots r_{b2}(u).
 \end{aligned} \label{sec4.3.1:eq4}
\end{equation}
We thus recognize $\tau_D(u)=\operatorname{Tr}_b T_b(u)$ as the transfer matrix of the periodic spin-$\tfrac12$ XXX chain with sites ordered as $1,3,\ldots,N-1,N,N-2,\ldots,2$.

For the $D(u)$ block, we make use of the crossing symmetry of the bulk $R$-matrices, which implies $\widehat M_a(u)=[M_a(-u-2)]^{c_a}$, with $c_a$ defined in eq.~\eqref{sec3.2:eq14}. Using the RTT relation for $M_a$ at spectral parameters $u$ and $-u-2$, together with the identity $(2u+2)[k^-_a(u)]^{c_a}+k^-_a(u)=-(2u+1)k^-_a(-u-2)$, we obtain
\begin{equation}
 (2u+2)[X_a^{(N)}(u)]^{c_a}=-X_a^{(N)}(u)-(2u+1)X_a^{(N)}(-u-2). \label{sec4.3.1:eq5}
\end{equation}
The upper left block of $[X_a^{(N)}(u)]^{c_a}$ is the conjugated transpose of $D(u)$ in the auxiliary space $b$ and therefore has the same trace as $D(u)$. Taking the trace of this block over $b$ on both sides of eq.~\eqref{sec4.3.1:eq5}, we obtain
\begin{equation}
 (2u+2)\operatorname{Tr}_b D(u)=-\operatorname{Tr}_b A(u)-(2u+1)\operatorname{Tr}_b A(-u-2). \label{sec4.3.1:eq6}
\end{equation}
 Substituting eqs.~\eqref{sec4.3.1:eq4} and~\eqref{sec4.3.1:eq6} into eq.~\eqref{sec4.3.1:eq3} and recalling that $N=2L$, we obtain
\begin{equation}
 \begin{aligned}
 \widetilde t_D(u)&=f_+(u)(u+2)^N\tau_D(u)+f_-(u)u^N\tau_D(-u-2),\\
 f_+(u)&=(u+1)\left(u+\tfrac32\right),\qquad f_-(u)=(u+1)\left(u+\tfrac12\right).
 \end{aligned} \label{sec4.3.1:eq7}
\end{equation}

For $m$ $D$-excitations with Bethe roots $d_1,\ldots,d_m$, the eigenvalue of the periodic XXX transfer matrix $\tau_D(u)$ is expressed in terms of
the first Baxter $Q$-function $P(u)$ as~\cite{Faddeev:1996iy}
\begin{equation}
 \mu_D(u)=(u+1)^N\frac{P(u-1)}{P(u)}+u^N\frac{P(u+1)}{P(u)},\qquad P(u)=\prod_{\alpha=1}^m(u-d_\alpha). \label{sec4.3.1:eq8}
\end{equation}
The corresponding eigenvalue of the open chain transfer matrix is therefore
\begin{equation}
 \Lambda_D(u)=f_+(u)(u+2)^N\mu_D(u)+f_-(u)u^N\mu_D(-u-2). \label{sec4.3.1:eq9}
\end{equation}
For the reference state, we have $P(u)=1$. The two terms in $\mu_D(u)$ and their crossed counterparts then give the four contributions to the reference state eigenvalue $\Lambda_0(u)=\sum_{i=1}^4 F_i(u)$,
\begin{equation}
 \begin{aligned}
 F_1(u)&=f_+(u)(u+1)^N(u+2)^N, & F_2(u)&=f_+(u)u^N(u+2)^N,\\
 F_3(u)&=f_-(u)u^N(u+2)^N, & F_4(u)&=f_-(u)u^N(u+1)^N .
 \end{aligned} \label{sec4.3.1:eq10}
\end{equation}
Under the crossing transformation $u\mapsto -u-2$, $F_1$ and $F_4$ are interchanged, as are $F_2$ and $F_3$. Since $f_+(u)+f_-(u)=2(u+1)^2$, the sum of $F_2$ and $F_3$ reproduces the middle term in eq.~\eqref{sec4.2:eq7}.

\subsubsection{Second-level excitations and the analytic Bethe ansatz}

To incorporate $R$-excitations, we first write the eigenvalue in eq.~\eqref{sec4.3.1:eq9} as a sum over the four channels of eq.~\eqref{sec4.3.1:eq10},
\begin{equation}
 \begin{aligned}
 \Lambda_D(u)={}&F_1(u)\frac{P(u-1)}{P(u)}+F_2(u)\frac{P(u+1)}{P(u)}\\
 &+F_3(u)\frac{P(-u-1)}{P(-u-2)}+F_4(u)\frac{P(-u-3)}{P(-u-2)} .
 \end{aligned} \label{sec4.3.2:eq1}
\end{equation}
The first two terms correspond to the incident channels, which are mapped to channels 4 and 3, respectively, under the crossing transformation $u\mapsto -u-2$. We now make the assumption that the $R$-excitations dress only channels 2 and 3. Within this minimal dressing ansatz, we assign the factor $Q(u+c)/Q(u)$ to channel 2, where $c$ is a shift to be determined. Crossing symmetry then fixes the dressing factor for channel 3 to be $Q(-u-2+c)/Q(-u-2)$.

For a generic $R$-root $r_b$ satisfying $Q(r_b)=0$, cancellation of the pole at $u=r_b$ between channels 2 and 3 requires that $Q(-r_b-2)=0$ as well. We therefore take the second Baxter $Q$-function to be
\begin{equation}
 Q(u)=\prod_{b=1}^{m_R}(u-r_b)(u+r_b+2),\qquad Q(-u-2)=Q(u). \label{sec4.3.2:eq2}
\end{equation}
Since $Q(-u-2+c)=Q(u-c)$, our analytic Bethe ansatz for the open chain eigenvalue with both $D$- and $R$-excitations reads
\begin{equation}
 \begin{aligned}
 \Lambda_{R,D}(u)={}&F_1(u)\frac{P(u-1)}{P(u)}
                    +F_2(u)\frac{P(u+1)}{P(u)}\frac{Q(u+c)}{Q(u)}\\
 &+F_3(u)\frac{P(-u-1)}{P(-u-2)}\frac{Q(u-c)}{Q(u)}
  +F_4(u)\frac{P(-u-3)}{P(-u-2)} .
 \end{aligned} \label{sec4.3.2:eq3}
\end{equation}
For $Q(u)=1$ this reduces to $\Lambda_D(u)$. Therefore we can express the eigenvalue of a general excited state as
\begin{equation}
 \Lambda_{R,D}(u)=\sum_{i=1}^4 F_i(u)A_i(u), \label{sec4.3.2:eq4}
\end{equation}
with the four dressing functions given as
\begin{equation}
 \begin{aligned}
 A_1(u)&=\frac{P(u-1)}{P(u)}, &
 A_2(u)&=\frac{P(u+1)}{P(u)}\frac{Q(u+c)}{Q(u)},\\
 A_3(u)&=\frac{P(-u-1)}{P(-u-2)}\frac{Q(u-c)}{Q(u)}, &
 A_4(u)&=\frac{P(-u-3)}{P(-u-2)}.
 \end{aligned} \label{sec4.3.2:eq5}
\end{equation}

\subsubsection{Antisymmetric fusion and the dressing constraint}

The transfer matrix eigenvalue for a general excited state in eq.~\eqref{sec4.3.2:eq3} still contains an undetermined shift $c$. To fix $c$, we impose a relation among the dressing functions motivated by antisymmetric fusion. The fusion method was originally introduced in ref.~\cite{Kulish:1981gi} and later extended to open chains in ref.~\cite{Mezincescu:1991ke}. An excellent and detailed account of this method can be found in the recent textbook by Arutyunov~\cite{Arutyunov_2026}, while its application to the ABJM spin chain is discussed in ref.~\cite{Bai:2025mpw}.

We consider four transfer matrices with shifted spectral parameters $u_i=u+i-1$, $i=1,\ldots,4$, and fuse their auxiliary spaces in the totally antisymmetric channel. With the normalization $R(v)=v\mathsf I+\mathsf P$, the projector onto the totally antisymmetric subspace $\wedge^4 V$ can be written as
\begin{equation}
 \begin{aligned}
 B&=\tfrac1{288}R_{12}(-1)R_{13}(-2)R_{14}(-3)R_{23}(-1)R_{24}(-2)R_{34}(-1)\\
  &=\tfrac1{4!}\sum_{\sigma\in S_4}\operatorname{sgn}(\sigma)\,\mathsf P_\sigma .
 \end{aligned} \label{sec4.3.3:eq1}
\end{equation}
The dual projector $B^*$ is defined analogously on $(V^*)^{\otimes 4}$. Since $V$ is four-dimensional, both $\wedge^4 V$ and $\wedge^4 V^*$ are one-dimensional.

\begin{figure}[!htb]
 \centering
 \includegraphics[width=\linewidth]{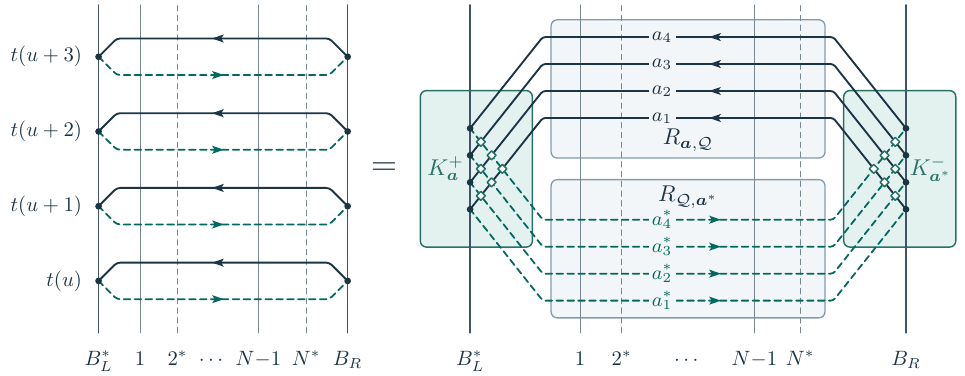}
 \caption{The product of four SNP transfer matrices (left) equals the auxiliary trace of the fused double row monodromy (right). The boxes represent the fused boundary $K$-matrices and bulk $R$-matrices.}
 \label{fig:antisymmetric-fusion}
\end{figure}

Figure~\ref{fig:antisymmetric-fusion} illustrates the fusion of the four SNP transfer matrices $t(u_i)$ defined in eq.~\eqref{sec3.3:eq4}. We denote the four auxiliary spaces collectively by $\boldsymbol a=(a_1,a_2,a_3,a_4)$ and the ordered set of bulk sites by $\mathcal Q=(1,2^*,\ldots,N-1,N^*)$. At each boundary, the four reflection matrices combine with the mixed $R$-matrices acting on the auxiliary spaces to give the fused boundary matrices $K^+_{\boldsymbol a}$ and $K^-_{\boldsymbol a^*}$. Similarly, the bulk $R$-matrices in the upper and lower rows combine into the fused matrices $R_{\boldsymbol a,\mathcal Q}$ and $R_{\mathcal Q,\boldsymbol a^*}$, respectively, with the sites ordered as in eqs.~\eqref{sec3.3:eq1} and~\eqref{sec3.3:eq2}. For the explicit construction of these fused $K$- and $R$-matrices, we refer to ref.~\cite{Bai:2025mpw}. Inserting the identity $\mathsf I=B^*+(\mathsf I-B^*)$ into the auxiliary trace, we decompose the product of the four transfer matrices into two contributions,
\begin{equation}
 \begin{aligned}
 \mathbb T^{(4)}(u)&=K^+_{\boldsymbol a}(u)R_{\boldsymbol a,\mathcal Q}(u)K^-_{\boldsymbol a^*}(u)R_{\mathcal Q,\boldsymbol a^*}(u),\\
 \prod_{i=1}^4t(u_i)&=\operatorname{Tr}_{\boldsymbol a^*}\mathbb T^{(4)}(u)
 =t_{\wedge^4}(u)+\operatorname{Tr}_{\boldsymbol a^*}\!\left[\mathbb T^{(4)}(u)(\mathsf I-B^*)\right].
 \end{aligned} \label{sec4.3.3:eq2}
\end{equation}
Here $t_{\wedge^4}(u)=\operatorname{Tr}_{\boldsymbol a^*}[\mathbb T^{(4)}(u)B^*]$ is the contribution from the totally antisymmetric auxiliary space.

In the totally antisymmetric channel, the fused right boundary $K$-matrix maps the auxiliary space $\wedge^4 V^*$ to $\wedge^4 V$. Since both spaces are one-dimensional, we can write
\begin{equation}
 B K^-_{\boldsymbol a^*}(u)B^*=\bigl(B\overline C^{\otimes4}B^*\bigr)\otimes d_{B_R}(u). \label{sec4.3.3:eq3}
\end{equation}
Here $d_{B_R}(u)$ acts on the right boundary space. Since both $\wedge^4 V^*$ and $\wedge^4 V$ are $SU(2)_R$ singlets, the $SU(2)_R$ invariance of the fused $K$-matrix implies $[d_{B_R}(u),g]=0$ for all $g\in SU(2)_R$. By Schur's lemma, we therefore have $d_{B_R}(u)=\kappa_-(u)\mathsf I_{B_R}$. The same argument applies to the left boundary and to each bulk site, where the local space $\mathbf 2_R\otimes\mathbf 2_D$ carries an irreducible representation of $SU(2)_R\times SU(2)_D$. It follows that the quantum determinant is proportional to the identity on the full Hilbert space, $t_{\wedge^4}(u)=\Delta(u)\mathsf I_{\mathcal H_{\mathrm{open}}}$.

Evaluating this scalar on the reference state and using the four channels in eq.~\eqref{sec4.3.1:eq10} gives
\begin{equation}
 \begin{aligned}
 \Delta(u)&=\tfrac1{16}(u+1)(u+2)(u+3)(u+4)(2u+1)(2u+3)(2u+7)(2u+9)\\
 &\quad\times\bigl[u(u+1)^2(u+2)(u+3)(u+4)^2(u+5)\bigr]^N\\
 &=F_1(u+3)F_2(u+2)F_3(u+1)F_4(u).
 \end{aligned} \label{sec4.3.3:eq4}
\end{equation}
Each of the four channels thus contributes once to $\Delta(u)$, and the spectral shifts $3,2,1,0$ are precisely those of antisymmetric fusion parameters. Since $t_{\wedge^4}(u)$ is proportional to the identity, its eigenvalue $\Delta(u)$ is the same for all states. Motivated by this observation, we conjecture that the same factorization holds for excited states upon replacing each $F_i$ by its dressed counterpart $F_i A_i$ in eq.~\eqref{sec4.3.2:eq4},
\begin{equation}
 \Delta(u)=(F_1 A_1)(u+3)\,(F_2 A_2)(u+2)\,(F_3 A_3)(u+1)\,(F_4 A_4)(u). \label{sec4.3.3:eq5}
\end{equation}
Comparing the two expressions for $\Delta(u)$, we obtain the following constraint on the dressing functions,
\begin{equation}
 A_1(u+3)A_2(u+2)A_3(u+1)A_4(u)=1. \label{sec4.3.3:eq6}
\end{equation}
Similar constraints on the dressing functions have been used
in the analytic Bethe ansatz for open spin chains with SNP
boundaries~\cite{Doikou:2000yw,Arnaudon:2004sd,Arnaudon:2006ii}
and for periodic $\mathfrak{gl}(n)$ spin chains~\cite{Arnaudon:2004vd}. In these works, the dressing constraints are stated without
a detailed derivation from the fusion relations. In our case, the presence of operator-valued $K$-matrices introduces additional difficulties in the derivation.
We therefore regard the dressing relation in~\eqref{sec4.3.3:eq6} as a conjecture and leave its rigorous
proof for future work.

Substituting the dressing functions in eq.~\eqref{sec4.3.2:eq5} into this constraint, we find that all factors involving the first Baxter $Q$-function $P(u)$ cancel out, leaving
\begin{equation}
 Q(u+2+c)Q(u+1-c)=Q(u+2)Q(u+1). \label{sec4.3.3:eq7}
\end{equation}
For $m_R>0$, comparing the coefficients of $u^{4m_R-2}$ on both sides yields $c(c+1)=0$. Since the eigenvalue becomes independent of the $R$-roots for $c=0$, the only nontrivial solution is $c=-1$.

\subsubsection{Bethe ansatz equations}
Having fixed $c=-1$, we now derive the Bethe equations by requiring the analyticity of $\Lambda_{R,D}(u)$ in eq.~\eqref{sec4.3.2:eq3}. For generic simple roots, only channels 1 and 2 have a pole at $u=d_a$. Requiring their residues to cancel and using the definitions of the two Baxter $Q$-functions $P(u)$ and $Q(u)$ in eqs.~\eqref{sec4.3.1:eq8} and~\eqref{sec4.3.2:eq2}, respectively, we obtain
\begin{equation}
 \left(\frac{d_a+1}{d_a}\right)^N
 =\prod_{\substack{j=1\\j\ne a}}^{m}\frac{d_a-d_j+1}{d_a-d_j-1}
  \prod_{b=1}^{m_R}\frac{(d_a-r_b-1)(d_a+r_b+1)}{(d_a-r_b)(d_a+r_b+2)},
 \qquad a=1,\ldots,m . \label{sec4.3.4:eq1}
\end{equation}

Similarly, at an $R$-root $u=r_b$, the residues of channels 2 and 3 must cancel. In the ratio $-Q(r_b+1)/Q(r_b-1)$, the root $r_b$ and its crossing partner $-r_b-2$ together contribute a factor $(2r_b+3)/(2r_b+1)$. This factor cancels against $f_+(r_b)/f_-(r_b)$ in the residue condition, leaving
\begin{equation}
 \frac{P(r_b+1)P(-r_b-2)}{P(r_b)P(-r_b-1)}
 =\prod_{\substack{\ell=1\\\ell\ne b}}^{m_R}\frac{(r_b-r_\ell+1)(r_b+r_\ell+3)}{(r_b-r_\ell-1)(r_b+r_\ell+1)},
 \qquad b=1,\ldots,m_R . \label{sec4.3.4:eq2}
\end{equation}
By crossing symmetry, the cancellation of poles at $u=-d_a-2$ and $u=-r_b-2$ imposes no additional constraints. For $m_R=0$, eq.~\eqref{sec4.3.4:eq1} reduces to the Bethe equations of the periodic spin-$\tfrac12$ XXX chain of length $N$.

\section{SNP $K$-matrices from integrable boundary states}
\label{sec5}

In section~\ref{sec3.2}, we obtained the reflection matrix of the flavored ABJM chain by solving the SNP reflection equation with an internal $SU(2)_R$ space. Here we show that the $K$-matrix associated with the chiral one-site integrable boundary state constructed in ref.~\cite{Bai:2026hun} reproduces the same reflection matrix upon projection onto the appropriate chiral subspace.

\subsection{ABJM $KT$-relations}

Consider the periodic ABJM spin chain with Hilbert space $(V\otimes V^*)^{\otimes L}$ and monodromy matrices $T_a(z)$ and $T_{a^*}(z)$ defined in eqs.~\eqref{sec2.1:eq6} and~\eqref{sec2.1:eq7}, respectively. We define a 1-site matrix product state (MPS) as a spin chain state with an internal space $W$ and 1-site translational invariance. To construct such a state, we assign the same matrix $\omega_I\in\operatorname{End}(W)$ to $|I\rangle\in V$ on odd sites and to $|\bar I\rangle\in V^*$ on even sites. We denote the resulting matrix product by $|\Phi\rangle$ and take its trace over $W$ to obtain the 1-site MPS $|\Psi\rangle$,
\begin{equation}
 |\Phi\rangle=\sum_{I_1,\ldots,I_{2L}=1}^4\omega_{I_1}\cdots\omega_{I_{2L}}\,
 |I_1,\bar I_2,\ldots,I_{2L-1},\bar I_{2L}\rangle,\qquad |\Psi\rangle=\operatorname{Tr}_W|\Phi\rangle.
 \label{sec5.1:eq1}
\end{equation}
The chiral $KT$-relation intertwines the fundamental monodromy with the antifundamental monodromy at the crossed spectral parameter~\cite{Bai:2026hun,Gombor:2021uxz,Gombor:2021hmj},
\begin{equation}
 T_a(z)|\Phi\rangle\mathcal K_a(z)=\mathcal K_a(z)T_{a^*}(-z-2)|\Phi\rangle.
 \label{sec5.1:eq2}
\end{equation}
Note that the entries of $\mathcal K_a(z)$ also act on $W$, so the order of the operators in eq.~\eqref{sec5.1:eq2} matters. If $\mathcal K_a(z)$ is invertible for generic $z$, we can multiply on the right by its inverse and trace over the auxiliary and internal spaces to obtain the chiral integrability condition $t_V(z)|\Psi\rangle=t_{V^*}(-z-2)|\Psi\rangle$. A 1-site MPS $|\Psi\rangle$ satisfying this condition is called a chiral 1-site integrable boundary state. We now impose the following two local $KT$-relations on the local block $|\Omega\rangle=\omega_I|I\rangle$,
\begin{equation}
 \begin{aligned}
 R_{a1}(z)|\Omega\rangle_1\mathcal K_a(z)&=\mathcal K_a(z)\bar R_{a1}(-z-2)|\Omega\rangle_1,\\
 \bar R_{a2}(z)|\Omega\rangle_2\mathcal K_a(z)&=\mathcal K_a(z)R_{a2}(-z-2)|\Omega\rangle_2.
 \end{aligned} \label{sec5.1:eq3}
\end{equation}
It is straightforward to verify that the state constructed from $|\Omega\rangle$ by eq.~\eqref{sec5.1:eq1} is a chiral 1-site integrable MPS. We also note that the two local $KT$-relations are sufficient but not necessary for this construction, so a block that does not satisfy eq.~\eqref{sec5.1:eq3} can still yield a chiral 1-site integrable MPS. A solution of both relations can be obtained by taking the internal $W$ to be the four-dimensional Dirac spinor space and the $\omega_I$ to be Euclidean Clifford generators
\begin{equation}
 \{\omega_I,\omega_J\}=2\delta_{IJ}\mathsf I_W,\qquad
 [\mathcal K_a(z)]^{I}{}_{J}=2z\,\delta_{IJ}\mathsf I_W+\omega_I\omega_J.
 \label{sec5.1:eq4}
\end{equation}
The matrix $\mathcal K_a(z)$ in the $KT$-relation need not satisfy a reflection equation. However, for the above integrable pair, $K(u):=\mathcal K(-u-1)$ satisfies the SNP reflection equation.

\subsection{Chiral projections of 1-site integrable states}

The Dirac space $W$ decomposes into two Weyl spaces under the chirality operator $\Gamma_5$.  We denote $W_+=(\mathbf2,\mathbf1)$ and $W_-=(\mathbf1,\mathbf2)$ under $SU(2)_R\times SU(2)_D$, with
\begin{equation}
 \Gamma_5=\omega_1\omega_2\omega_3\omega_4,\qquad P_\pm=\tfrac12(\mathsf I_W\pm\Gamma_5),\qquad W_\pm=P_\pm W .
 \label{sec5.2:eq1}
\end{equation}
Since each $\omega_I$ anticommutes with $\Gamma_5$, the products $\omega_I\omega_J$ commute with $\Gamma_5$ and preserve each Weyl subspace. Thus the solution $\mathcal K_a(z)$ in eq.~(\ref{sec5.1:eq4}) is block diagonal, $P_\pm\mathcal K_a(z)P_\mp=0$. Since the bulk $R$-matrices act trivially on $W$, each block of $\mathcal K_a(-u-1)$ separately satisfies the SNP reflection equation. 

In terms of the matrix units $E_{IJ}$ of auxiliary space $V_a$, the operator form of $\mathcal K_a(z)$ is
\begin{equation}
 \mathcal K_a(z)=2z\mathsf I+\sum_{I,J=1}^4 E_{IJ}\otimes\omega_I\omega_J .
 \label{sec5.2:eq2}
\end{equation}
For the flavored ABJM chain, we identify $W_+$ with the internal $SU(2)_R$ space at the right boundary. The chiral projection onto $W_+$ gives the right boundary projected $K$-matrix,
\begin{equation}
 -\tfrac12 P_+\mathcal K_a(-u-1)P_+
 =u\mathsf I+\mathsf P^R_{a,B_R}
 =k^-_a(u).
 \label{sec5.2:eq3}
\end{equation}
Restoring the map $\overline C_{a^*}:V_a^*\to V_a$ and applying the crossing transformation of eq.~\eqref{sec3.2:eq14} for the left boundary, we recover
\begin{equation}
 \begin{aligned}
 K^-_{a^*}(u)&=(u\mathsf I+\mathsf P^R_{a,B_R})(\overline C_{a^*}\otimes\mathsf I_{B_R}),\\
 K^+_a(u)&=\big[(u+1)\mathsf I+\mathsf P^{*R}_{a^*,B_L^*}\big](\underbar{$C$}_a\otimes\mathsf I_{B_L^*}).
 \end{aligned} \label{sec5.2:eq4}
\end{equation}
These are exactly the two reflections in the double-row transfer matrix~\eqref{sec3.3:eq4}, whose logarithmic derivative gives the flavored ABJM Hamiltonian.

An analogous connection was found for the $SO(6)$ scalar chain of $\mathcal N=4$ super Yang--Mills theory. In section~6.3 of ref.~\cite{Pozsgay:2018dzs}, Pozsgay, Piroli and Vernier solved the square-root relation for the one-site MPS with local matrices $(\omega_1,\ldots,\omega_6)=(\sigma_1,\sigma_2,\sigma_3,0,0,0)$, where the $\sigma_i$ are Pauli matrices acting on a two-dimensional internal space. After crossing, their eq.~(140) reproduces the operator-valued reflection matrix obtained by DeWolfe and Mann for the one-loop open chain in the defect theory~\cite{DeWolfe:2004zt}. In the ABJM chain the corresponding boundary doublet emerges by selecting a Weyl component of the four-dimensional Clifford space.

\section{Conclusion}
\label{sec6}

In this work, we have revisited the question of integrability in the flavored ABJM model. An earlier coordinate Bethe ansatz calculation showed that the magnon reflection matrices and the bulk $S$-matrix satisfy the boundary Yang--Baxter equation~\cite{Bai:2017jpe}, suggesting that the open chain is integrable. However, the consistency of factorized magnon scattering was not by itself sufficient to establish the integrability of the full open chain, and a rigorous proof had long been missing. We provide such a proof within the algebraic Bethe ansatz by constructing operator-valued $K$-matrices that satisfy the SNP reflection equation and showing that the resulting commuting double row transfer matrices generate the full two-loop Hamiltonian obtained from field theory. Based on this construction, we combined the nested algebraic Bethe ansatz with an analytic Bethe ansatz and used a dressing relation motivated by fusion to obtain the spectrum and the coupled Bethe equations for the $D$-   and $R$-excitations. Finally, we showed that the right boundary $K$-matrix can also be recovered by a chiral projection of the Clifford solution of the local $KT$-relations for a chiral one-site integrable state of the closed ABJM spin chain~\cite{Bai:2026hun}.

Although the energies predicted by our Bethe equations agree well with those obtained by exact diagonalization for short chains, our derivation still rests on the assumption that the quantum determinant on an excited state is given by the product of the four dressed terms evaluated at the fusion shifts. We would like to outline two possible directions for our future work on this problem. The first is to reverse the roles of the $R$- and $D$-excitations. In the present construction, we incorporate $R$-excitations by dressing the eigenvalues of states with only $D$-excitations. One could instead introduce $R$-excitations at the first level of nesting, starting from the sector in which all $D$-spins are polarized and the $R$-spins form a periodic XXX chain. Its exact spectrum could then be used to fix the dressing shift independently of fusion, although this argument would still rely on the minimal dressing ansatz. A second approach would be to derive the spectrum directly from the reflection algebra by adapting the nested algebraic Bethe ansatz for open chains with even twisted Yangian symmetry~\cite{Gerrard:2017igy} to the operator-valued boundary reflection matrices of the flavored model. The dressing relation would then follow directly from the action of the transfer matrix on regular Bethe vectors.

Our construction provides a new integrable alternating open spin chain model with a concrete realization in flavored ABJM theory. Within this framework, we can construct mesonic operators in larger sectors and investigate whether their anomalous dimension matrices produce integrable Hamiltonians. Even within the sector
considered here, the completeness of the Bethe ansatz for
arbitrary chain lengths remains an open question. For $N=2$
and $N=4$, we have verified that our Bethe equations reproduce
all distinct transfer matrix eigenvalues obtained by exact
diagonalization. To investigate completeness for larger $N$,
one could first construct a rational $Q$-system for our Bethe
equations by generalizing the $Q$-systems proposed
in~\cite{Marboe:2016yyn,Nepomechie:2019gqt,Gu:2022dac}
and then count the physical solutions using Gr\"obner bases
from computational algebraic geometry~\cite{Jiang:2017phk}.

We also found a connection between the SNP reflection matrix and the chiral 1-site integrable boundary state. An analogous relation was previously identified in the defect spin chain of $\mathcal N=4$ super Yang--Mills theory, where the operator-valued reflection matrix can be recovered from 1-site integrable matrix product state~\cite{Pozsgay:2018dzs,DeWolfe:2004zt}. In the present model, the $SU(2)_R$ projection of the 1-site Clifford solution reproduces the mesonic reflection matrix, while the complementary projection gives a reflection matrix for an $SU(2)_D$ boundary doublet. It would be interesting to explore whether this second reflection matrix has a field theory interpretation.
\section*{Acknowledgments}
We would like to thank Jun-Peng~Cao, Hui-Huang~Chen, Yu-Peng~Wang and Wen-Li~Yang for very helpful discussions.
This work was supported by the National Natural Science
Foundation of China (NSFC) under Grant Nos.~12375066,
11975164, and 12647102 for J.-B.~W. and Grant No.~12165002
for N.~B.
\paragraph{AI disclosure.}
We made extensive use of AI tools for English text proofreading,
figure preparation, code generation, and assistance with numerical calculations and analytical derivations. The authors take full responsibility for the content of this work.

\begin{appendix}

\section{Numerical checks on short chains}
\label{app:abjm-short-chains}

\subsection{Direct solution of the Bethe equations}
\label{app:abjm-direct}

For open chains with $N=2,4,6$ bulk sites, we obtained the roots $\{d_a\}$ and $\{r_b\}$ by solving the coupled Bethe equations~\eqref{sec4.3.4:eq1} and~\eqref{sec4.3.4:eq2} directly. For the solutions in Table~\ref{tab:abjm-roots}, substituting~\eqref{sec4.3.2:eq3} into~\eqref{sec3.4:eq12} gives the energy in units of $\lambda^2$,
\begin{equation}
  E_{\mathrm{BA}}
  =-\left.\frac{\mathrm d}{\mathrm du}
       \log\frac{P(u-1)}{P(u)}\right|_{u=0}
  =-\sum_{a=1}^{m}\frac{1}{d_a(d_a+1)},
  \qquad P(u)=\prod_{a=1}^{m}(u-d_a).
  \label{eq:abjm-root-energy}
\end{equation}
We independently obtained $E_{\mathrm{ED}}$ by exact diagonalization (ED) of the Hamiltonian $\Gamma^{(2)}/\lambda^2$ in~\eqref{sec2.2:eq7}. For all 22 examples, the two energies agree to the precision shown.

\begin{table}[!htbp]
  \centering
  \small
  \setlength{\tabcolsep}{3.3pt}
  \renewcommand{\arraystretch}{1.24}
  \begin{tabular*}{\linewidth}{@{\extracolsep{\fill}}ccllrr@{}}
    \hline
    $N$ & $(N_D,N_R)$ & $\{d_a\}$ & $\{r_b\}$ &
    $E_{\mathrm{BA}}$ & $E_{\mathrm{ED}}$ \\
    \hline
    2 & $(1,0)$ & $-0.5$ & $\varnothing$ & 4.000000 & 4.000000 \\
    2 & $(0,1)$ & $-0.5+0.5i$ & $-1$ & 2.000000 & 2.000000 \\
    2 & $(1,1)$ & $-0.5\pm0.5i$ & $-1+0.707107i$ & 4.000000 & 4.000000 \\
    2 & $(1,1)$ & $-0.5\pm0.288675i$ & $-1$ & 6.000000 & 6.000000 \\
    2 & $(1,2)$ & $-0.5,-0.5\pm0.909588$ & $-1,0.168771$ & 0.535898 & 0.535898 \\
    \hline
    4 & $(1,0)$ & $-0.5+0.5i$ & $\varnothing$ & 2.000000 & 2.000000 \\
    4 & $(0,1)$ & $-0.5+0.866025i$ & $-1$ & 1.000000 & 1.000000 \\
    4 & $(2,0)$ & $-0.5\pm0.288675i$ & $\varnothing$ & 6.000000 & 6.000000 \\
    4 & $(1,1)$ & $-0.5\pm1.207107i$ & $-1+1.306563i$ & 1.171573 & 1.171573 \\
    4 & $(1,1)$ & $-0.5\pm0.207107i$ & $-1+0.541196i$ & 6.828427 & 6.828427 \\
    4 & $(0,3)$ & $-0.5,-0.5\pm0.429253i$ & $-1$ & 8.605551 & 8.605551 \\
    4 & $(1,3)$ & $\begin{array}{@{}l@{}}-0.5\pm0.145131i,\\-0.5\pm0.574194i\end{array}$
      & $\begin{array}{@{}l@{}}-1,\\-1+0.371579i\end{array}$ & 10.828427 & 10.828427 \\
    \hline
    6 & $(1,0)$ & $-0.5+0.866025i$ & $\varnothing$ & 1.000000 & 1.000000 \\
    6 & $(0,1)$ & $-0.5+1.207107i$ & $-1$ & 0.585786 & 0.585786 \\
    6 & $(1,1)$ & $-0.5\pm1.866025i$ & $-1+1.931852i$ & 0.535898 & 0.535898 \\
    6 & $(1,1)$ & $-0.5\pm0.133975i$ & $-1+0.517638i$ & 7.464102 & 7.464102 \\
    6 & $(1,2)$ & $-0.5,-0.5\pm0.288675i$ & $-1,0.154701$ & 10.000000 & 10.000000 \\
    6 & $(3,0)$ & $-0.5,-0.5\pm1.008758$ & $\varnothing$ & 1.394449 & 1.394449 \\
    6 & $(0,3)$ & $-0.5,-0.5\pm0.263913i$ & $-1$ & 10.256838 & 10.256838 \\
    6 & $(0,4)$ & $\begin{array}{@{}l@{}}-0.5\pm0.129473i,\\-0.5\pm0.525012i\end{array}$
      & $-1$ & 11.302187 & 11.302187 \\
    6 & $(3,1)$ & $\begin{array}{@{}l@{}}-0.5\pm0.140338i,\\-0.5\pm0.556242i\end{array}$
      & $-1+0.294246i$ & 10.991015 & 10.991015 \\
    6 & $(1,3)$ & $\begin{array}{@{}l@{}}-0.5\pm0.104944i,\\-0.5\pm0.358882i\end{array}$
      & $\begin{array}{@{}l@{}}-1,\\-1+0.301086i\end{array}$ & 12.942332 & 12.942332 \\
    \hline
  \end{tabular*}
  \caption{Selected solutions of the coupled Bethe equations. The labels $(N_D,N_R)$ count down spins of each type.\label{tab:abjm-roots}}
\end{table}

\subsection{Spectral completeness for $N=2$ and $N=4$}
\label{app:abjm-completeness}

\begin{figure}[htbp]
\centering
\includegraphics[width=0.96\linewidth]{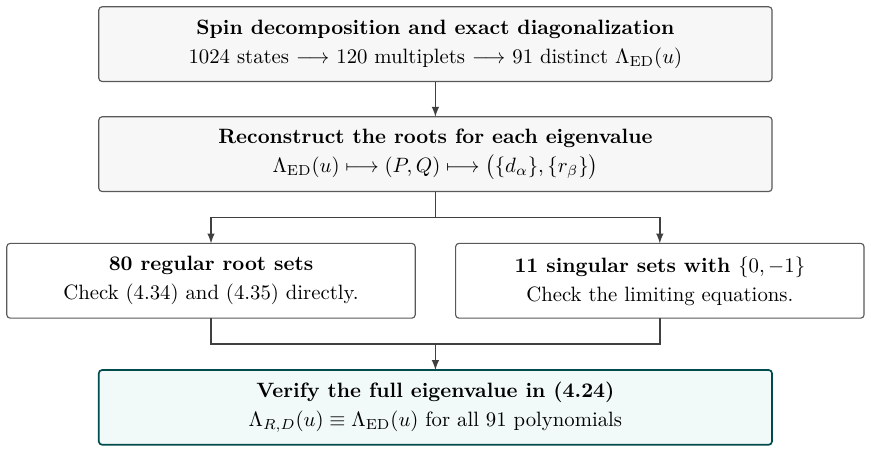}
\caption{Spectral completeness check for $N=4$. The transfer matrix spectrum provides a stronger test of Bethe ansatz completeness than the Hamiltonian spectrum alone.}
\label{fig:abjm-strategy}
\end{figure}

Having checked the energies of selected Bethe solutions in Table~\ref{tab:abjm-roots}, we now examine the spectral completeness of the analytic Bethe ansatz for $N=2$ and $N=4$. For each distinct transfer matrix eigenvalue $\Lambda_{\mathrm{ED}}(u)$ obtained by exact diagonalization, we reconstruct the Baxter polynomials $P$ and $Q$ and verify that~\eqref{sec4.3.2:eq3} reproduces $\Lambda_{\mathrm{ED}}(u)$ for all values of $u$. We also verify that the corresponding roots satisfy the coupled Bethe equations, with an appropriate regularization for singular solutions. Figure~\ref{fig:abjm-strategy} illustrates the procedure for $N=4$.

\paragraph{Spin multiplets and exact diagonalization.}
The $SU(2)_R\times SU(2)_D$ symmetry in~\eqref{sec4.1:eq3} allows us to label the irreducible multiplets by the total spins
\begin{equation}
   j_D=\frac{N}{2}-a,\qquad j_R=\frac{N+2}{2}-b .
   \label{eq:abjm-spin}
\end{equation}
The multiplicity of each representation is
\begin{equation}
   h_{ab}=
   \left[\binom{N}{a}-\binom{N}{a-1}\right]
   \left[\binom{N+2}{b}-\binom{N+2}{b-1}\right],
   \label{eq:abjm-multiplicity}
\end{equation}
where $\binom{L}{-1}=0$. Each highest-weight state generates a multiplet of dimension
\begin{equation}
   g_{ab}=(N+1-2a)(N+3-2b).
   \label{eq:abjm-dimension}
\end{equation}
Summing over all multiplets gives the dimension of the full Hilbert space,
\begin{equation}
   \dim\mathcal H=\sum_{a=0}^{N/2}\sum_{b=0}^{N/2+1}h_{ab}g_{ab}=4^{N+1}.
   \label{eq:abjm-hilbert}
\end{equation}
For even $N$ both spins are integers. Each multiplet therefore contributes one state to the sector $S_D^z=S_R^z=0$, whose dimension equals the number of independent highest-weight states,
\begin{align}
   N_{\mathrm{HW}}=\sum_{a,b}h_{ab}
   =\binom{N}{N/2}\binom{N+2}{(N+2)/2}.
\end{align}
Each multiplet has a common transfer matrix eigenvalue. Within the zero magnetization sector, $\widetilde t(1)$ has a nondegenerate spectrum in each $(j_D,j_R)$ block for both lengths. Since the transfer matrices commute, the eigenvectors of $\widetilde t(1)$ are common eigenvectors of the whole family. We computed $\Lambda_{\mathrm{ED}}(u)$ on each such vector using~\eqref{sec3.3:eq10}.

\paragraph{Reconstruction of the Baxter polynomials.}
Following~\eqref{sec4.3.1:eq8} and~\eqref{sec4.3.2:eq2}, we sought monic polynomials of the form
\begin{equation}
   P(u)=\prod_{\alpha=1}^{m}(u-d_\alpha),\qquad
   Q(u)=q((u+1)^2),\qquad
   q(w)=\prod_{\beta=1}^{m_R}\bigl[w-(r_\beta+1)^2\bigr].
   \label{eq:abjm-pq}
\end{equation}
We first determine the coefficients of $P(u)$ by matching the Taylor expansions of $\Lambda_{\mathrm{ED}}(u)P(u)$ and $F_1(u)P(u-1)$ around $u=0$ up to order $u^{N-1}$,
\begin{equation}
   \Lambda_{\mathrm{ED}}(u)P(u)-F_1(u)P(u-1)
   =\mathcal{O}(u^N).
   \label{eq:abjm-reconstruct-p}
\end{equation}
We next substitute $\Lambda_{\mathrm{ED}}(u)$ into~\eqref{sec4.3.2:eq3} with $c=-1$ and multiply both sides by $P(u)P(-u-2)Q(u)$. Comparing the coefficients of each power of $u$ yields a linear system for the coefficients of $q(w)$. For $m=N+1$, the preceding Taylor expansion leaves one coefficient of $P(u)$ undetermined. We fix this coefficient by requiring that the linear system for $q(w)$ admit a solution. The zeros of $P(u)$ give the $D$-roots, while each zero $w_\beta$ of $q(w)$ determines an $R$-root through $r_\beta=-1\pm\sqrt{w_\beta}$. 

\paragraph{Regular and singular solutions.}
For regular solutions we verified~\eqref{sec4.3.4:eq1} and~\eqref{sec4.3.4:eq2} by checking both pole cancellation conditions and confirming that all denominators were nonzero. All singular solutions encountered for $N=2,4$ contain the
$D$-root pair $\{0,-1\}$, for which~\eqref{sec4.3.4:eq1}
and the energy formula~\eqref{eq:abjm-root-energy} are
ill-defined. To regularize these solutions, we multiply the
left-hand side of~\eqref{sec4.3.4:eq1} by
$\tau+(\tau-1)d_\alpha(d_\alpha+1)$, leaving
\eqref{sec4.3.4:eq2} unchanged. We verify that each singular
solution is recovered from regular solutions of the deformed
Bethe equations in the limit $\tau\to1$.

For both regular and singular solutions, we find that all superficial poles in~\eqref{sec4.3.2:eq3} cancel and that the resulting polynomial $\Lambda_{R,D}(u)$ agrees with $\Lambda_{\mathrm{ED}}(u)$ coefficient by coefficient. We then compute the energy from the logarithmic derivative of the transfer matrix eigenvalue according to~\eqref{sec3.4:eq12},
\begin{equation}
   E_{\mathrm{BA}}=\frac{3N}{2}+\frac{5}{3}
   -\frac{\Lambda'_{R,D}(0)}{\Lambda_{R,D}(0)}.
   \label{eq:abjm-logder}
\end{equation}
In all cases, the resulting energies agree exactly with those obtained by exact diagonalization of the Hamiltonian~\eqref{sec2.2:eq7}. 

\begin{table}[!htbp]
   \centering
   \small
   \setlength{\tabcolsep}{3pt}
   \renewcommand{\arraystretch}{1.2}
   \begin{tabular*}{\linewidth}{@{\extracolsep{\fill}}cccccccc@{}}
     \hline
     $N$ & $\dim\mathcal H$ & $N_{\mathrm{HW}}$ & Distinct $E$
       & Distinct $\Lambda_{\mathrm{ED}}$ & Regular & Singular & Reconstructed \\
     \hline
     2 &   64 &  12 &  6 & 10 &  9 &  1 & 10 \\
     4 & 1024 & 120 & 48 & 91 & 80 & 11 & 91 \\
     \hline
   \end{tabular*}
   \caption{Spectral completeness for $N=2$ and $N=4$.}
   \label{tab:abjm-coverage}
\end{table}
Some multiplets share the same $\Lambda_{\mathrm{ED}}(u)$. For $N=4$, 29 polynomials each occur in two spin sectors, so the 120 multiplets give $120-29=91$ distinct polynomials. We recovered all 91 at $N=4$ and all 10 at $N=2$ (Table~\ref{tab:abjm-coverage}). This supports spectral completeness at both lengths. 

\end{appendix}

\end{document}